\documentclass{iopjournal}

\usepackage{amsmath}
\usepackage{amssymb}
\usepackage{graphicx}
\usepackage{booktabs}

\NewDocumentCommand{\ylm}{>{\SplitArgument{1}{,}}O{l,m}}{\ylmaux#1}
\newcommand{\ylmaux}[2]{%
	{}_{\scriptscriptstyle -2}\mkern-2mu
	Y_{\mkern-1mu\scriptscriptstyle #1#2}}

\begin{document}
	\title{The Gravitational Engine: Generating Steady Thrust from Asymmetric Gravitational Wave Emission}
	
	\author{Shaun David Brocus Fell\orcid{0000-0002-8059-0359}}
    
	\affil{Advanced Propulsion Laboratory at Applied Physics, 477 Madison Avenue, New York, 10022, U.S.}
    
	\email{shaun@appliedphysics.org}
    
	
	\begin{abstract}
        Gravitational waves carry linear momentum, so a source that radiates preferentially in one direction recoils in the other. In nature this recoil is transient, producing the superkicks of merging black holes only at coalescence. Earlier propulsion proposals have relied on approximate vacuum solutions with unspecified sources or on elaborate matter couplings. However, to our knowledge, no compact, externally driven source has been shown to sustain a steady gravitational wave thrust, nor has the maximum thrust per unit radiated power been determined. In this paper, we address both. We first hold two identical spheres on a fixed circular orbit with equal and opposite spins kept tangent to their trajectories, freezing the superkick configuration in place. Interference between their mass and current quadrupole radiation then produces a constant thrust along the orbital axis, which we compute to first post-Newtonian order, including the mass and stresses of the supporting rod. Spheres of $1.4\,M_\odot$ and radius $11$~km, $60$~km apart and driven at $43.4$~Hz orbital and $100$~Hz spin frequencies, accelerate at about $9.8\,\mathrm{m\,s^{-2}}$. We then derive a universal bound on the thrust-to-power ratio of gravitational radiation of given multipole content, set by the largest zero of a Jacobi polynomial. The bound caps a pure quadrupole at two-thirds of the photon-rocket limit $1/c$ and approaches that limit only as higher multipoles are added. Rather than demand relativistic internal motion, we supply these multipoles through geometry. Borrowing from end-fire antennas, we phase-lock non-spinning orbiting pairs stacked along a common axis, so that pairs radiating symmetrically on their own together beam one way. A 16-pair array reaches $92.3\%$ of $1/c$, well beyond the quadrupole bound. Both configurations demand extreme power and structural strength, but establish that steady, collimated gravitational wave propulsion is permitted in principle, approaching a gravitational analogue of the photon rocket.
	\end{abstract}
	
	\section{Introduction}
	
	It is known that gravitational waves, in addition to energy and angular momentum, can carry away linear momentum from the source, under suitable configurations~\cite{PhysRevD.46.1517, Schnittman_2008, Racine_2009}. Compact object binaries, where the constituents have non-zero spin angular momentum, in general emit all three types of fluxes. The energy and angular momentum fluxes are primarily responsible for evolving the orbital parameters of the system and, in general, the orientations of the orbit, while linear momentum flux affects the center-of-mass motion of the system. This gives rise to the phenomenon of a recoil velocity. Both numerical relativity and analyses at future null infinity have confirmed this phenomenon~\cite{Gerosa_2018, dambrosio2022gravitationalwavesfullnonlinear}. This emission of linear momentum leads the remnant object to be endowed with a non-zero coordinate velocity relative to the center of mass of the system. 
	
	On the flip side, it's been shown that radiative information at future null infinity can be used to probe quantities of interest from the bulk spacetime, including four momentum~\cite{dambrosio2022gravitationalwavesfullnonlinear}. This fact follows directly from the BMS balance laws~\cite{AshtekarII:2020, Ashtekar:1978zz}. This relation has been exploited to compute expected remnant kick velocities in numerical studies, in addition to gravitational memory effects~\cite{AshtekarII:2020, PhysRevD.104.024051}. The flux of linear momentum has been studied in the past~\cite{Bonnor1961, Peres1962}, including for its uses as potential future propulsion techniques~\cite{Bonnor_1997, Fontana2005, baker2000, cameron_2001, Pais2017}. In particular, anisotropic linear momentum flux from a system imparts a recoil force on the system itself. These studies have either focused on the purely metric properties of the system, e.g.~\cite{Bonnor_1997}, or complicated matter couplings that lead to gravitational quadrupole radiation, e.g.~\cite{EMGWCavity,stephensonLFGW}.

    Here, we show anisotropic gravitational radiation, for the purposes of building a type of `gravitational engine', need not be sourced by complicated geometries nor complex matter configurations. We present two types of solutions reminiscent of compact object binaries. Black hole binaries with non-trivial spin angular momenta can lead the resulting remnant black hole to have extremely large linear velocities due to the linear momentum flux in the gravitational radiation. This recoil velocity turns out to be tightly coupled to the spin vector orientations of each constituent~\cite{Brgmann2008}.

    In the spirit of constructing such a gravitational engine, the system is supposed to be composed of two massive spherical objects connected by a strong rod, which is here idealized as inextensible, held on a fixed circular orbit by an external drive. This rod will radiate dominantly in the quadrupole term with zero leading-order octupole and current quadrupole emission, as the rod has no mass asymmetry nor angular momentum dipole (due to the idealization), and so does not produce any recoil force of its own but modifies it through the mass quadrupole and, at next-to-leading order, the current octupole. Since this recoil force comes from interference between terms in the strain tensor of different orders in the velocity expansion, after introducing the basic leading order quantities, we will work to next-to-leading order in the strain and derive the first post-Newtonian (1PN) corrections in Sec.~\ref{sec:postnewton}. Here we include the corrections due to a finitely thick rod, to more completely describe the system. It will turn out that the interference between the mass quadrupole and current quadrupole terms gives rise to the steady recoil force, which depends strongly on the relative phase between the two. The maximum recoil force agrees with certain configurations in binary inspirals called `superkick' configurations, where the remnant object is endowed with a massive recoil velocity reaching thousands of km/s~\cite{Gonzalez2007, Campanelli2007}. 

    The black-hole-kick analog system must keep its spins in precise orientations throughout the usage of the rocket in order to maintain constant thrust. This spin configuration places very large requirements on the structural properties of the rod. In the spirit of constructing a near-future gravity-mediated propulsion concept, we sought to eliminate the large torsional and torque stresses by finding configurations that do not require spin. End-fire antennas provide inspiration here. By eliminating the internal spin of each constituent but stacking the individual `dumbbell' systems along the angular momentum axis, much higher efficiencies in the emitted power can be obtained while substantially reducing the internal stresses. The stacked array emits gravitational radiation super-directionally with efficiencies approaching the photon rocket in the asymptotic limit of infinite emitters.

    The rest of the paper is organized as follows. Sec.~\ref{sec:engine} lays out the basic configuration for the system drawing inspiration from black hole superkicks. Its setup, leading-order quantities, and fundamental maximum efficiencies are computed, as well as the first post-Newtonian equations for the system. Sec.~\ref{sec:endfireengine} then motivates and computes the leading-order radiated power from the end-fire-array inspired configuration, computing also the efficiency limits from various multipolar emissions. Sec.~\ref{sec:conclusion} concludes the discussion.

	\section{The Superkick Engine} \label{sec:engine}

	\subsection{The Setup}
\begin{figure}[h!]
		\centering
		\includegraphics[width=\textwidth]{"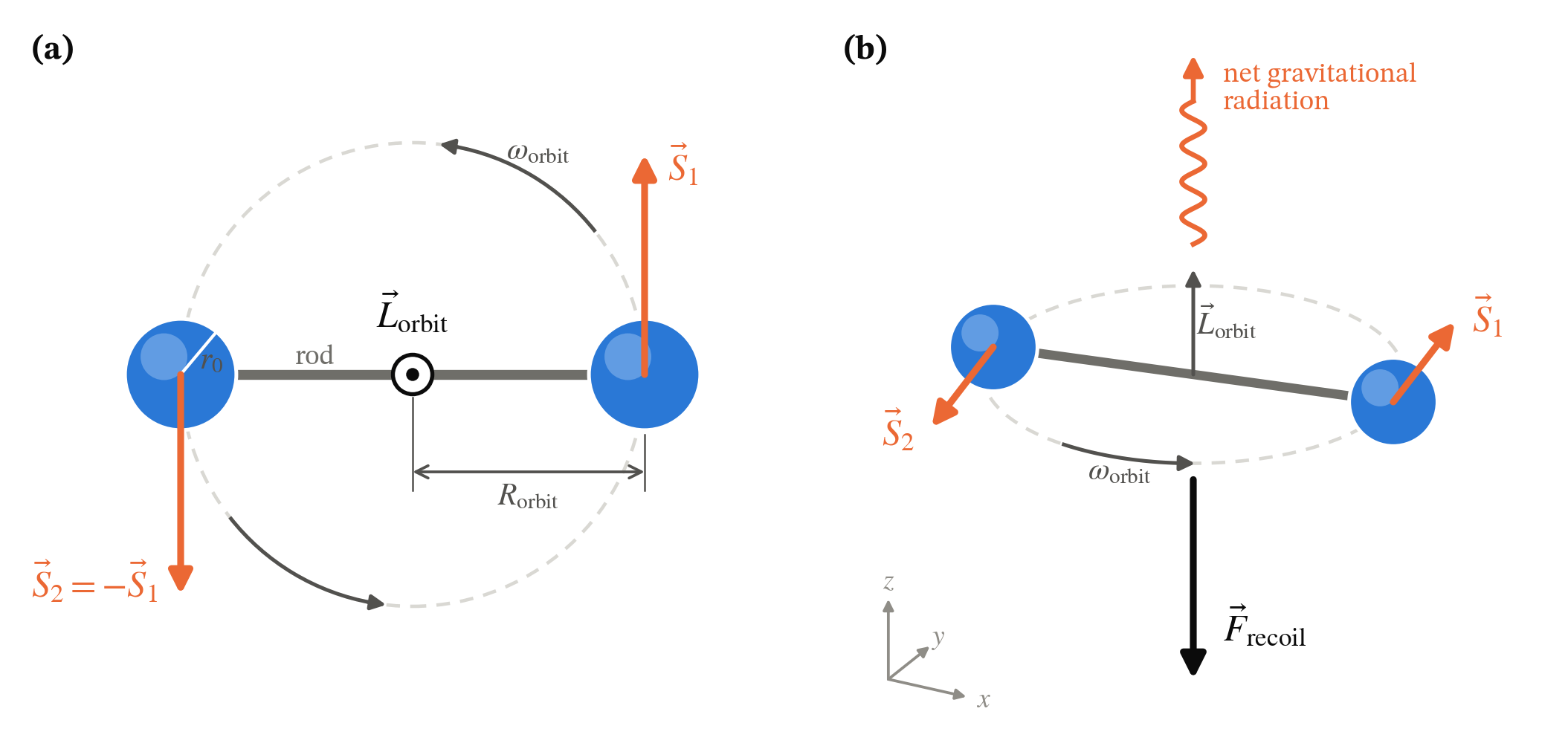"}
		\caption{Diagram of the first type of gravitational engine, analogous to black hole superkick configurations. Each spin vector is maintained tangent to the circular trajectory and anti-aligned to its partners. The gravitational emission becomes directional, with net orbit-averaged power preferentially emitted in the vertical direction, resulting in an equal thrust power in the opposite direction. a) A top-down view on the vertical axis shows the circular trajectory, spin orientations, and supporting rod structure. b) An offset view angle of the configuration shows the direction of the preferentially-emitted gravitational wave radiation along with the equal and opposite reactionary force.}
		\label{fig:sysdiagram}
	\end{figure}

	In this section, we consider two large spherical masses whose densities and radii are taken as free parameters. These balls are placed on a circular trajectory at a fixed radius $R_{\text{orbit}}$. Fixing the radius amounts to continuously applying mechanical forces to keep the masses from inspiralling, for example a rigid rod. At the Newtonian level, each mass is made to have a spin angular momentum $\vec{S}_{[1 / 2]} (t) = [{\scriptstyle +/-}] I \vec{\omega}_{\text{spin}}(t)$ continuously tangent to the circular trajectory, i.e. parallel to the unit vector $\hat{\phi}(t) = \langle -\sin(\omega_{\text{orbit}} t), \cos(\omega_{\text{orbit}} t), 0 \rangle$, where $I = \frac{2}{5} M r_0^2$ is the moment of inertia of a uniform solid sphere of mass $M$ and radius $r_0$, and $\vec{\omega}_{\text{spin}}(t)$ is the spin vector with magnitude $\omega_{\text{spin}}$. Moreover, both masses are completely identical with identical spin magnitudes but oppositely oriented spin vectors, $\vec{S}_1(t) = - \vec{S}_2(t)$. For the circular trajectory, there is also an orbital angular momentum vector $\vec{L}_{\text{orbit}}$. A diagram of such a system is shown in Fig.~\ref{fig:sysdiagram}.
	
	In the following sections, the gravitational radiation is analyzed, along with the recoil force, mechanical forces on the rod, and radiated power.
	
	\subsection{Basic Theory} \label{sec:eng1basictheory}
	The gravitational strain amplitude is first expressed in terms of the multipole moments of the source system's energy-momentum tensor as~\cite{maggioregw} in the transverse-traceless (TT) gauge,
	
	\begin{equation} \label{eq:strainexpanded}
		h^{TT}_{ij}(t,\vec{x}) = \frac{1}{r} \frac{4 G}{c^4} \Lambda_{ij,kl}(\vec{n}) \left[ S^{kl} + \frac{1}{c} n_{m}\dot{S}^{kl,m} + O(\frac{1}{c^2}) \right]_{ret}
	\end{equation}
	
	where $\vec{n}$ is the unit vector in the direction of $\vec{x}$, $\Lambda(\vec{n})$ is the projection tensor onto the transverse-traceless gauge, and
	\begin{equation}
		S^{ij}(t) = \int d^3x T^{ij}(t, \vec{x})
	\end{equation}
	\begin{equation} S^{ij, k\dots l}(t) = \int d^3x T^{ij}(t, \vec{x}) x^k \dots x^l
	\end{equation}
	
	This can be recast into the mass and momentum multipoles as
	
	\begin{equation} \label{eq:strainmoments}
		h^{TT}_{ij}(t,\vec{x}) = \frac{1}{r} \frac{4 G}{c^4} \Lambda_{ij,kl}(\vec{n}) \left[ 
		\frac{1}{2}\ddot{M}^{kl} + \frac{1}{c} n_{m}\left( \frac{1}{6} \dddot{M}^{klm} + \frac{1}{3} \left[ \ddot{P}^{k,lm} + \ddot{P}^{l,km} -2 \ddot{P}^{m,kl} \right]\right) + O(\frac{1}{c^2}) \right]_{ret}
	\end{equation}
	
	which are defined as 
	
	\begin{align}
		M^{i\dots l} &= \frac{1}{c^2} \int d^3x T^{00} x^i \dots x^l \\
		P^{i,k\dots l} &= \frac{1}{c} \int d^3 x T^{0i}x^k \dots x^l
	\end{align}
		
	For the system in Fig.~\ref{fig:sysdiagram}, the spins undergo fixed precession around the center of mass (CoM). This changing angular momentum dipole gives rise to mass current quadrupole radiation. Moreover, the mass octupole vanishes due to the mass symmetry, leaving only mass quadrupole and current quadrupole radiation contributing to the gravitational strain tensor. For these Newtonian-level calculations, the rod is taken to be massless. Its mass and stress contributions are included in Sec.~\ref{sec:postnewton}.
	
	These contributions are simple to compute at this order. The mass density function is the standard Newtonian expression for a binary. Assuming compact spheres near the Keplerian frequency allows the invocation of the effacement principle~\cite{Damour1984, Blanchet2014}. Hence, we assume point mass expressions
	\begin{equation}
		\rho(t, \vec{x}) = M \left[ \delta^3(\vec{x} - \vec{x}_0(t)) + \delta^3(\vec{x} + \vec{x}_0(t)) \right ]
	\end{equation}
	where $\vec{x}_0$ is the location of one of the masses, with the other located at $- \vec{x}_0(t)$. The angular momentum density takes the form
	\begin{align}
		\vec{j} = &M R_{\text{orbit}}^2 \omega_{\text{orbit}} \hat{z} \left[ \delta^3(\vec{x} - \vec{x}_0(t)) + \delta^3(\vec{x} + \vec{x}_0(t)) \right ]\\ \nonumber
		&+ \frac32 I \omega_{\text{spin}} \hat{s}(t) \left[ \delta^3(\vec{x} - \vec{x}_0(t)) - \delta^3(\vec{x} + \vec{x}_0(t)) \right ] 
	\end{align}
	where $\hat{s}(t)$ is the unit vector pointing in the direction of the spin of one of the masses. The factor of $\frac32$ arises because the spins are displaced from the origin.
	
	The mass current quadrupole is then defined as
	\begin{equation}
		J^{ij} = \int d^3 x j^i x^j
	\end{equation}
	
	For the circular trajectory, $\vec{x}_0(t) = R_{\text{orbit}}\langle \cos(\omega_{\text{orbit}} t), \sin(\omega_{\text{orbit}} t), 0 \rangle$. Moreover, to account for generic orientations of the spin vectors, while maintaining both spins antiparallel, we perform a 2D rotation of the spin vectors relative to the circular tangent. Let $(\hat{r}, \hat{\phi}, \hat{z})$ denote the standard cylindrical basis vectors, which corotates with the spheres. Then we define the spin vector
    \begin{equation}
        \hat{s}(t) = \cos(\Theta) \hat{\phi} + \sin(\Theta)\cos(\Phi) \hat{r} + \sin(\Theta)\sin(\Phi) \hat{z}
    \end{equation}

    With this definition, the current quadrupole is
    \begin{equation}
		J^{ij} = \frac{6}{5} M \omega_{spin} r_0^2 R_{orbit} \hat{s}^i(t) \hat{r}^j(t)
	\end{equation}
	Moreover, the current quadrupole is related to the second moment of the momentum vector via
	\begin{equation}
		P^{k,lm} + P^{l,km} - 2 P^{m,kl} = \epsilon^{mkp}J^{p,l} + \epsilon^{mlp}J^{p,k}
	\end{equation}
    
    The mass quadrupole is unaffected by this rotation, which is 
	
	\begin{equation}
		M^{ij} = M R_{orbit}^2 \begin{bmatrix}
			1 + \cos(2 \omega_{orbit} t) && \sin(2 \omega_{orbit} t) && 0 \\
			\sin ( 2 \omega_{orbit} t) && 1 - \cos(2 \omega_{orbit} t) && 0 \\
			0 && 0 && 0
		\end{bmatrix}
    \end{equation}

	Together with the vanishing octupole tensor, the full gravitational wave strain can be computed from these expressions using Eq.~\ref{eq:strainmoments}. 
    
    \subsection{Radiated Power}
    
    The power emitted in a given solid angle is then
	
	\begin{equation}
		\frac{d P_E}{d \Omega} = \frac{r^2 c^3}{32 \pi G} \langle \dot{h}_{ij}^{TT} \dot{h}_{ij}^{TT}
		\rangle
	\end{equation}
	
	Additionally, the emitted angular momentum power per solid angle is
	\begin{equation}
		\frac{d P_J^{\,i}}{d \Omega} = \frac{ r^2 c^3 }{32 \pi G} \langle - \epsilon^{ikl} \dot{h}_{ab}^{TT} x^k \partial^l h_{ab}^{TT} + 2 \epsilon^{ikl}\dot{h}_{al}^{TT} h_{ak}^{TT} \rangle
	\end{equation}

	Integrating the energy flux over the upper and lower hemisphere, we find the total power emitted in each hemisphere. As the general expressions for the power emitted per solid angle in terms of $\Theta$ and $\Phi$ are large, we state the expressions for $\Theta=\Phi=0$ here and relegate the complete expressions to App.~\ref{app:fullexp}. The power emitted in the top +z direction is
	\begin{equation}
	P(\text{upper hemisphere}) = 	\frac{32 G M^2 R_{orbit}^2 \omega_{orbit}^6 \left( 90 c^2 R_{orbit}^2 + 135 c R_{orbit} r_0^2 \omega_{\text{spin}} + \frac{288}{5} r_0^4 \omega_{\text{spin}}^2 \right)}{225 c^7}
	\end{equation}
	and in the -z direction
	\begin{equation}
		P(\text{lower hemisphere}) = 	\frac{32 G M^2 R_{orbit}^2 \omega_{orbit}^6 \left( 90 c^2 R_{orbit}^2 - 135 c R_{orbit} r_0^2 \omega_{\text{spin}} + \frac{288}{5} r_0^4 \omega_{\text{spin}}^2 \right)}{225 c^7}
	\end{equation}
	which, for $\omega_{\text{spin}} > 0$, is smaller than in the upper hemisphere. The fractional excess power emitted into the upper hemisphere is
	\begin{equation}
		\frac{\Delta P}{P(\text{upper hemisphere})} = \frac{270 c R_{orbit} r_0^2 \omega_{\text{spin}}}{90 c^2 R_{orbit}^2 + 135 c R_{orbit} r_0^2 \omega_{\text{spin}} + \frac{288}{5} r_0^4 \omega_{\text{spin}}^2}
	\end{equation}

	The total angular momentum flux, averaged over a complete orbit, is purely in the vertical direction with magnitude
	
	\begin{equation}
		P_{J_z} = \frac{G \omega_{\text{orbit}}^5}{180 c^7} \left( 3474 A_{c}^2 + 1152 c^2 A_{q}^2 + 1134 A_{c}^2 \left( \cos(2 \Theta) + 2 \cos(2 \Phi) \sin(\Theta)^2 \right) \right)
	\end{equation}
	
	where $A_{c} = \frac{4}{5} M r_0^2 R_{\text{orbit}} \omega_{\text{spin}}$ is the mass current quadrupole amplitude and $A_{q} = 2 M R_{\text{orbit}}^2$ is the mass quadrupole amplitude. Due to the higher order computation of the gravitational wave strain, the mass quadrupole term must also be computed to next-to-leading order. These next-to-leading corrections are treated in Sec.~\ref{sec:postnewton}.

     \subsection{The Recoil Force}

    Given the total radiated power in a given solid angle, we can compute the total recoil force as follows. For massless particles (like the graviton), the momentum is related to the total energy via
    \begin{equation}
        |\vec{p}| = \frac{E}{c}
    \end{equation}
    In a given direction defined by the unit vector $\hat{n}$, the momentum vector is
    \begin{equation}
        \vec{p} = \frac{E}{c} \hat{n}
    \end{equation}
    Since emitted power is directly related to the rate of change of energy, we have the differential relation
    \begin{equation}
        d E = \frac{dP}{d \Omega} d\Omega dt
    \end{equation}
    Thus, it follows that
    \begin{equation}
        d \vec{p} = \frac{dE}c \hat{n} = \frac{1}{c} \frac{dP}{d\Omega} \hat{n}d\Omega dt
    \end{equation}
    Thus, the force per solid angle is
    \begin{equation}
        \frac{d \vec{F}}{d\Omega} = \frac{d \dot{\vec{p}}}{d\Omega} = \frac{1}{c} \frac{dP}{d\Omega} \hat{n}
    \end{equation}
    By Newton's third law, the recoil force is then
    \begin{equation}
    \vec{F}_{\text{recoil}} = \frac{-1}{c} \oint \frac{dP}{d\Omega} \hat{n} d \Omega = \frac{-1}{c} \int \frac{dP(\vec{n})}{d \Omega} \vec{n} \;\sin(\theta)d\theta d\phi
	\end{equation}
    which is precisely equal and opposite to the linear momentum flux for a radiating system.

    For our system, we find the average recoil force, averaged over a complete cycle, to be
    \begin{align}
        \vec{F}_{\text{recoil}} =& \langle 0,0,-\frac{256 G A_{c} A_{q} \omega_{\text{orbit}}^6 \cos(\Theta)}{15 c^7} \rangle \label{eq:recoil} \\
        =& \langle 0, 0, - \frac{1024 G M^2 r_0^2 R_{\text{orbit}}^2 \omega_{\text{orbit}}^6 \omega_{\text{spin}} \left(2 c^2 R_{\text{orbit}} \right) \cos(\Theta)}{75c^9} \rangle 
    \end{align}

    Directly following from this, the recoil acceleration of the radiating system is then
    \begin{equation}
        \vec{a}_{\text{recoil}} = \langle 0, 0, - \frac{512 G M r_0^2 R_{\text{orbit}}^2 \omega_{\text{orbit}}^6  \omega_{\text{spin}} \left(2 c^2 R_{\text{orbit}} \right)\cos(\Theta)}{75c^9} \rangle 
    \end{equation}

    \subsection{Efficiency Metric}
	
	To estimate the efficiency of the engine's ability to convert input power to raw thrust, we compute the thrust-to-power figure of merit, which we define as
	
	\begin{equation} \label{eq:efficiency}
		\alpha \equiv \frac{ | \vec{F}_{\text{recoil}}|}{P_E}\;.
	\end{equation}
    This efficiency metric measures the fraction of the radiated momentum that is not cancelled by emission in other directions. In the steady state, the drive supplies $P_E$, so $\alpha$ measures also the thrust per unit input power, provided there are no other losses. 
	
	We then define $A = 2 c^2 R_{\text{orbit}}$, $X = r_0^2\omega_{\text{spin}}$, $k = 768$, $a = 360$, and $b = \frac{4608}{5} c^2$, from which the efficiency becomes 

	\begin{equation}
	 \alpha = \frac{k A X |\cos(\Theta)|}{360 A^2 + \frac{3474}{5} c^2 X^2  + \frac{1134}{5} c^2 X^2 \left( \cos(2\Theta) + 2 \cos(2 \Phi)\sin(\Theta)^2\right)}
	\end{equation}
	
	We can find the maximum efficiency of this type of engine as follows. First, we can show that over the orientation angles, $\Theta=0$ produces the maximum for all spin ratios $\frac{A_c}{c A_q} < 2\sqrt{2/31} \approx 0.51$, which includes the optimum found below. Then the efficiency takes the form
	\begin{equation}
		\alpha = \frac{ k A X}{a A^2 + b X^2}
	\end{equation}
	By the AM-GM inequality, this is maximum when $a A^2 + b X^2 = 2 \sqrt{a b} A X$, thus
	\begin{equation}
		\alpha_{\text{max}} = \frac{k}{2 \sqrt{ab}} = \frac{2}{3c} 
	\end{equation}
	The maximum efficiency occurs when the spin-ratio $u = \frac{A_c}{c A_q}$ equals $0.5$ and at tangential spin orientation $\Theta=0$.

    The maximum efficiency of converting the gravitationally-radiated power into usable thrust is fundamentally limited to $66.7\%$, given the simple implementation in Fig.~\ref{fig:sysdiagram}. However, this theoretical limit is unattainable since the maximum occurs when $X = \sqrt{\frac{a}{b}} A$, or when $r_0 \omega_{\text{spin}} = \frac{5}{4} \frac{R_{\text{orbit}}}{r_0}c > c$, so the surfaces of the balls are travelling faster than the speed of light. For physically attainable spins, $r_0 \omega_{\text{spin}} \ll c$, the efficiency instead reduces to
    \begin{equation}
        \alpha \simeq \frac{16}{15 c^2} \frac{ r_0^2 \omega_{\text{spin}}}{R_{\text{orbit}}}
    \end{equation}
    in the limit of small spin ratio $u$, which is far below the naive limit. Moreover, spin-induced oblateness of each sphere contributes to the mass quadrupole, reducing this efficiency even further by a factor of $(1 + \kappa_Q u^2)$, to leading order in $u$, for spin-induced quadrupole constant $\kappa_Q$, Sec.~\ref{sec:postnewton}.

    \subsection{Energy Budget and Velocity Change} \label{sec:energybudget}
    
     A useful secondary figure of merit is the velocity change acquired for a given energy
    input. Suppose the energy is drawn from on-board stores and dissipative losses are
    ignored, so that the input energy equals the radiated energy. Radiating $dE$ in the
    instantaneous rest frame then lowers the rest mass of the entire assemblage by
    $d\mathcal{M} = -dE/c^2$ while imparting an impulse $\alpha\, dE$, with $\alpha$ defined
    in Eq.~\ref{eq:efficiency}. Four-momentum conservation gives the rapidity increment
    $d\vartheta = \alpha c\, dE/(\mathcal{M} c^2) = -\alpha c\, d\mathcal{M}/\mathcal{M}$, thus
    \begin{equation} \label{eq:rocket}
        \vartheta = \alpha c \ln \frac{\mathcal{M}_i}{\mathcal{M}_f}, \qquad
        \Delta v = c \tanh\left[ \alpha c \ln \frac{\mathcal{M}_i}{\mathcal{M}_f} \right]
                 = c \tanh\left[ \alpha c \ln \frac{1}{1 - E_{\text{in}}/(\mathcal{M}_i c^2)} \right],
    \end{equation}
    where $\Delta v$ is measured in the initial rest frame and
    $E_{\text{in}} = (\mathcal{M}_i - \mathcal{M}_f)c^2$ is the total energy radiated,
    summed in the instantaneous rest frame. Equivalently,
    \begin{equation}
        E_{\text{in}} = \mathcal{M}_i c^2 \left( 1 - \left[ \frac{c - \Delta v}{c + \Delta v} \right]^{1/(2 \alpha c)}\right),
    \end{equation}
    which reduces to the photon rocket for $\alpha c = 1$. For $E_{\text{in}} \ll \mathcal{M}_i c^2$,
    \begin{equation}
        \Delta v \simeq \frac{\alpha E_{\text{in}}}{\mathcal{M}_i},
    \end{equation}
    so each unit of radiated energy delivers an impulse $\alpha \leq 1/c$.

	\subsection{Post-Newtonian Corrections to the Recoil} \label{sec:postnewton}
    Equation ~\ref{eq:recoil} captures only the leading-order term of an expansion in $\frac{v^2}{c^2}$ and $\frac{G M}{R_{\text{orbit}}c^2}$, where $v = R_{\text{orbit}} \omega_{\text{orbit}}$. It also assumes a rod of negligible mass. Post-Newtonian corrections to the gravitational wave recoil have been studied extensively for freely inspiralling binaries~\cite{PhysRevD.46.1517, Kidder1995, Racine_2009}. However, these results rely on the binary freely following geodesic motion, whereas in our system the rod holds the radius fixed, so the forces and torques it exerts must be included in the force. Here, we derive the first post-Newtonian (1PN) correction to the recoil for the dominant case $\Theta=0$. 

    \subsubsection{Source Model} \label{sec:sourcemodel}

    Here, we will assume, at least initially, that the spheres are sufficiently compact that the effacement principle can be reasonably invoked~\cite{Damour1983}, which implies the low-efficiency regime since $u \ll 1$. Newtonian finite-size effects will nonetheless be discussed, such as oblateness modifications. This approximation allows us to replace the spheres by rotating point particles obeying the Mathisson-Papapetrou-Dixon equation~\cite{Mathisson1937,Papapetrou1951,Dixon1970}, extending to include the force and torque exerted by the rod~\cite{CostaNatario2015}, with the Tulczyjew condition $S^{\mu \nu}p_{\nu} = 0$, moving in the 1PN harmonic-gauge field of its partner. The stress-energy tensor of each sphere is then
    \begin{equation} \label{eq:mpdstressenergy}
        T^{\mu \nu} = c \int d \tau \left[ p^{(\mu}u^{\nu)} \frac{\delta^4(x - z)}{\sqrt{-g}} - \nabla_{\rho} \left( S^{\rho (\mu}u^{\nu)} \frac{\delta^4(x-z)}{\sqrt{-g}} \right) \right]
    \end{equation}
    where the spin tensor is defined by $S^{i j} = \epsilon^{ijk}S^k$ for a sphere with spin-vector $S^k$, not to be confused with the stress moments of Sec.~\ref{sec:engine}. Here, $S^k$ is the spin in harmonic coordinates, which differs from the rest-frame spin $I \omega_{\text{spin}}$ by a factor of $(1 - 2U/c^2)$ at 1PN order.
    The non-gravitational force $\vec{F}$ that the rod applies to each sphere endows it with a `hidden momentum'~\cite{GrallaHarteWald2010,CostaNatario2015}. The Tulczyjew condition then implies
    \begin{equation}
        p^{\mu} = \frac{M^2}{\tilde{M}} u^{\mu} + \frac{1}{\tilde{M} c^2} \left( p_{\nu} \tau^{\mu \nu} + S^{\mu \nu} \dot{p}_{\nu}\right)
    \end{equation}
    where $-M^2c^2 = p_{\mu} p^{\mu}$ and $u^{\mu}p_{\mu} = - \tilde{M} c^2$ and torque tensor $\tau^{\mu \nu}=2\int d^3x  (x-z)^{[\mu}f^{\nu]}$ of the force density $f^{\mu}$ about the center of the sphere at $z^{\mu}$. We have assumed the rod acts as a pure couple to the spheres in their rest frame, $\tau^{\mu \nu}u_{\nu} = 0$. Then $p_{\nu} \tau^{\mu \nu}$ is the product of the torque and the hidden momentum, which are each first order in the spin, so this term is of second order. The difference between $\tilde{M}$ and $M$ appears at higher order in the spin, so to the 1PN correction terms, we can take $\tilde{M} = M$. The final sphere momentum expression is then
    \begin{equation} \label{eq:hiddenmomentum}
        p^{\mu} = M u^{\mu} + \frac{1}{M c^2} S^{\mu \nu} F_{\nu}
    \end{equation}
    where $\dot{p}^{\mu} \equiv \frac{D p^{\mu}}{d \tau} = F^{\mu}$ is the external four-force, up to the spin-curvature force which only enters here at second order in the spin.

    Since the multipole moments will entail integration of some function against the stress-energy tensor, it will be prudent to write the spin-term in Eq.~\ref{eq:mpdstressenergy} as
    \begin{equation}
        \nabla_{\rho}\left(B^{\rho \mu \nu} \frac{\delta^4}{\sqrt{-g}}\right) = \frac{1}{\sqrt{-g}} \partial_{\rho}\left(B^{\rho \mu \nu} \delta^4\right) + \frac{\delta^4}{\sqrt{-g}} u^{\lambda} \Gamma^{(\mu}_{\rho \lambda} S^{|\rho| \nu)} 
    \end{equation}
    where we have defined $B^{\rho \mu \nu} = S^{\rho (\mu}u^{\nu)}$. 

    The rod itself is modelled as a stiff thin rod with free-parameter line density $\lambda$ and mass $m_{\text{rod}} = 2 \lambda L$. We let the rod be of half-length $L$ that attaches to the surface of each sphere such that $L + r_0 = R_{\text{orbit}}$. There are several forces exerted on the rod that contribute to its own stress-energy tensor: the centrifugal force from the rotation, the gravitational force from the spheres, the self-gravity of the rod, and the forces transmitted to the rod from the end-points. Let $s$ be the harmonic-coordinate distance along the rod from the origin.
    \begin{itemize}
        \item The tensile force generated by the spheres' gravity is 
            \begin{equation}
                F_{\text{sph}\rightarrow \text{rod},grav}(s) = 2 G M R_{\text{orbit}} \lambda \frac{s^2-L^2}{(L^2 - R_{\text{orbit}}^2)(R_{\text{orbit}}^2-s^2)}
            \end{equation}

        \item The self-gravity of the rod requires assuming a finite thickness, with cross-sectional radius $\Delta$. Moreover, we average over the cross-sectional thickness to obtain an average self-force along the rod axis. Let 
        \begin{equation}
            F(z) = \text{Sgn}(z) \left( \ln \left( \frac{2 |z|}{\Delta}\right) + \frac{1}{4} + \frac{\Delta^2}{4 z^2} {}_4F_3\left(\begin{bmatrix} 1, 1, \frac{3}{2}, \frac{5}{2} \\ 2,3,4 \end{bmatrix} \; \frac{-4 \Delta^2}{z^2} \right) \right) 
        \end{equation}
        Thus, the gravitational potential from the rod is $U(s) = \lambda G \left(F(s+L) - F(s-L) \right)$. In the limit of a thin rod, we find the rod's own gravitational potential to be $U(s) = \lambda G \left[ \frac{1}{2} + \log \left( \frac{4 (L+s)(L-s)}{\Delta^2}\right)\right]$. The total self-force is then simply
        \begin{equation}
            F_s = \lambda \left( U(L) - U(s) \right)
        \end{equation}
        \item The centrifugal force manifesting as a fictitious outwards force generated by the rotation of the rod is
        \begin{equation}
            F_{cp} = \frac{1}{2} \lambda \omega_{\text{orbit}}^2 \left( L^2 - s^2 \right)
        \end{equation}
        \item Finally, the forces from the end of the rod are generated by the difference between the outward centrifugal force of the spheres and the gravitational compressive force pulling the spheres inwards.
        \begin{equation}
            F_{s\rightarrow b} = M \omega_{\text{orbit}}^2 R_{\text{orbit}} - \frac{G M^2}{4 R_{\text{orbit}}^2} + \frac{2 G \lambda L M}{L^2 - R_{\text{orbit}}^2}
        \end{equation}
    \end{itemize}
    The total tension is the sum of all these force components, yielding
    \begin{align}
        \vec{T}_{\text{tot}}(s) = &2 G M R_{\text{orbit}} \lambda \frac{s^2-L^2}{(L^2 - R_{\text{orbit}}^2)(R_{\text{orbit}}^2-s^2)} \hat{r} + \lambda \left( U(L) - U(s) \right) \hat{r} \\ \nonumber
        &+ \frac{1}{2} \lambda \omega_{\text{orbit}}^2 \left( L^2 - s^2 \right) \hat{r} + \left[  M \omega_{\text{orbit}}^2 R_{\text{orbit}} - \frac{G M^2}{4 R_{\text{orbit}}^2} + \frac{2 G \lambda L M}{L^2 - R_{\text{orbit}}^2} \right] \hat{r}
    \end{align}
    with radial outward force representing a positive tension. Between the end of the rod and the center of each sphere, $L < |s| \leq R_{\text{orbit}}$, the load is carried through the sphere at the constant end value $T_{\text{tot}}(L)$.

    The stress-energy tensor of the rod, integrated over its cross-section and correct to 1PN order, then follows directly from this.
    \begin{align}
        T^{00} &= \lambda\left( c^2 - U + \frac{v^2}{2}\right) + e(s)\\
        T^{0i} &= \lambda c v^i \left( 1 + \frac{v^2}{2c^2} - \frac{U}{c^2}\right) + \frac{1}{c} \left( e(s)v^i + t^{ij}v_j \right)\\
        T^{ij} &= \lambda v^i v^j + t^{ij}
    \end{align}
    where $e(s)$ is the internal energy per unit length and $t^{ij}$ is the integrated rest-frame stress. The tension part of $t^{ij}v_j$ is zero, since the motion is purely azimuthal. However, the torsion part is generically non-zero due to the presence of evolving spin vectors at the end of the rod. The spatial part of the rod's stress-energy tensor is therefore written as
    \begin{equation}
    	\int d^3x f T^{ij}_{\text{rod}, \text{stress}} = \int_{-R_{\text{orbit}}}^{R_{\text{orbit}}} ds \left[ - T_{\text{tot}}(s) \hat{r}^i \hat{r}^j f + K^{ijq} \partial_q f\right]_{\vec{x} = s \hat{r}}
    \end{equation}
    where we have defined $K^{ijq} = \frac{\mathfrak{M}}{2} \left(\hat{r}^i \epsilon^{jqm} + \hat{r}^j \epsilon^{iqm} \right) \hat{r}^m$ for twisting moment $\mathfrak{M} = S \omega_{\text{orbit}}$. The normalization follows from the torque transmitted across a cross-section $\tau^i = \int_A dA \epsilon^{ipk} x^p T^{kj} \hat{r}^j = \epsilon^{ipk} K^{kjp}\hat{r}^j = - \mathfrak{M}\hat{r}^i$~\cite{LandauLifshitz1986}. For a linearly elastic rod, the internal energy (averaged over the cross-section) is the tension times half the strain, $e = T^2 / (2 Y \mathcal{A})$ for Young's modulus $Y$ and cross-sectional area $\mathcal{A}$~\cite{LandauLifshitz1986}. It is normally negligible for regular materials, however there are cases in the current setup where the stress approaches its energy density. We therefore parameterize the internal energy by $e = \eta |T_{\text{tot}}|$. The dominant energy condition bounds the total energy per length as $\lambda c^2 + e \geq |T_{\text{tot}}|$. For a light rod, we assume the energy bound is saturated and take $\eta \rightarrow 1$, as for the Nambu-Goto string~\cite{VilenkinShellard1994}. In addition, the self-gravity of the rod is balanced by a transverse stress in its cross-section, $\frac{G \lambda^2}{2} \left( \delta^{ij} - \hat{r}^i \hat{r}^j \right)$.
    
    \subsubsection{Multipole Moments}
	The multipole moments are built from the following source densities~\cite{Blanchet2014}
	\begin{align}
		\sigma &= \frac{T^{00} + T^{kk}}{c^2} \\
		\sigma^i &= \frac{T^{0i}}{c}\\
		\sigma^{ij} &= T^{ij}
	\end{align}
	For convenience and alignment with the literature, define $\langle X \rangle \equiv \int d^3x X$. Then, to 1PN order and for spins parallel to the velocity, the sphere moments take the form
	\begin{align}
		\langle f \sigma_{\text{sph}} \rangle &= M \left[ 1 + \frac{3}{2} \frac{v^2}{c^2} - \frac{U}{c^2}\right] f \\
		\langle f \sigma_{\text{sph}}^i \rangle &= M f v^i \left[ 1 + \frac{v^2}{2c^2} - \frac{U}{c^2} \right] + \frac{1}{2} S^{ki} \left(1 - \frac{2U}{c^2} \right) \partial_k f - \frac{1}{2c^2} S^{ki} f \partial_k U + \frac{1}{2Mc^2} f S^{ij}F_j\\
		\langle f \sigma_{\text{sph}}^{ij} \rangle &= M v^i v^j f + \frac{1}{2} \left( S^{ki}v^j + S^{kj}v^i \right) \partial_k f
	\end{align}
	
	Here, $U = \frac{G M}{2R_{\text{orbit}}} + G \lambda \, \ln \frac{R_{\text{orbit}}+L}{R_{\text{orbit}}-L}$ is the potential at each sphere and $F_j$ is the force exerted on it by the rod. For the rod, a similar calculation is performed to find
	\begin{align}
		\langle f \sigma_{\text{rod}} \rangle &= \int_{-L}^L ds \lambda \left[ 1 + \frac{1}{c^2} \left( \frac{3}{2} \omega_{\text{orbit}}^2 s^2 - U_{\text{sph}}(s) - U_{\text{rod}}(s) + G \lambda \right) \right]f \\ &+ \frac{1}{c^2} \int_{-R_{\text{orbit}}}^{R_{\text{orbit}}} ds \left[ \eta |T_{\text{tot}}(s) | - T_{\text{tot}}(s) \right]f \\
		\langle f \sigma_{i,\text{rod}} \rangle &= \int_{-L}^L ds \lambda \omega_{\text{orbit}} s \hat{\phi}_i \left[ 1 + \frac{\omega_{\text{orbit}}^2 s^2}{2c^2} - \frac{U_{\text{sph}}}{c^2} \right] f + \frac{\mathfrak{M} \omega_{\text{orbit}}}{2c^2} \int_{-R_{\text{orbit}}}^{R_{\text{orbit}}} ds \partial_z (x_i f) \\
		\langle f \sigma_{ij,\text{rod}} \rangle &= \int_{-L}^L ds \left[ \lambda \omega_{\text{orbit}}^2 s^2 \hat{\phi}_i \hat{\phi}_j + \frac{G \lambda^2}{2} \left( \delta_{ij} - \hat{r}_i \hat{r}_j\right)\right]f - \int_{-R_{\text{orbit}}}^{R_{\text{orbit}}} ds T_{\text{tot}}(s) \hat{r}_i \hat{r}_j f \\\nonumber &+ \mathfrak{M} \int_{-R_{\text{orbit}}}^{R_{\text{orbit}}} ds \left[ \hat{r}_{(i}\hat{\phi}_{j)} \partial_z f - \hat{r}_{(i}\hat{z}_{j)} \hat{\phi}^k \partial_k f\right]
	\end{align}

	where $f$ is evaluated at $\vec{x} = s \hat{r}$. Here, $U_{\text{sph}}(s) = \frac{GM}{R_{\text{orbit}}-s} + \frac{GM}{R_{\text{orbit}}+s}$ is the potential of the spheres along the rod and $U_{\text{rod}}(s)$ is the rod's own potential $U(s)$ from Sec.~\ref{sec:sourcemodel}, where $s$ is the harmonic-coordinate distance along the rod. The trace of the torsion vanishes, so only the tension and the transverse stress enter $\sigma$. In the interest of computing the multipole moments, we keep only those terms that contribute to the 1PN corrections of the multipole moments, and not all the stress-energy tensor 1PN corrections themselves.
	
	With the contractions with the stress-energy tensors in hand, we can write down the full expressions for the mass and current moments, following~\cite{BlanchetDamour1989, Blanchet2014}. These moments are given by
	\begin{align}\label{eq:multipoles}
		I_L &= \int d^3 x \left[ \hat{x}_L \sigma + \frac{ |\vec{x}|^2 \hat{x}_L \partial_t^2 \sigma}{2c^2(2l+3)} - \frac{4 (2l+1) \hat{x}_{aL}\partial_t \sigma_a}{c^2(l+1)(2l+3)}\right]\\
		J_L &= \epsilon_{ab\langle i_l} \int d^3x \left[ \hat{x}_{L-1\rangle a} \Sigma_b + \frac{|\vec{x}|^2 \hat{x}_{L-1\rangle a}\partial_t^2 \sigma_b}{2 c^2 (2l+3)} - \frac{(2l+1)\hat{x}_{L-1\rangle ac}\partial_t \sigma_{bc}}{c^2(l+2)(2l+3)}\right] \\
		\Sigma_b &= \left(1 + \frac{4V}{c^2}\right)\sigma_b + \frac{1}{\pi G c^2} \partial_k V (\partial_b V_k - \partial_k V_b) \label{eq:multipoles3}
	\end{align}
	where $V = U$ and $V_i=U_i$ at the required order, with $U_i$ the potential sourced by $\sigma_i$, and $L$ denotes a multi-index rather than the rod half-length. Here, we dropped terms that vanish for this configuration, namely odd terms in the integrals under spatial parity transformation. The second term in Eq.~\ref{eq:multipoles3} has non-compact support and it enters at the same order as the 1PN spin terms. For computing these moments, we use the same techniques as laid out in Ref.~\cite{BlanchetBuonannoFaye2006}. The appropriate Hadamard finite part of the integral over the non-compact terms in Eq.~\ref{eq:multipoles3} is taken.
	
	Since these are standard lengthy computations, we simply state the results. We write the moments in the rotating basis, defined by
	\begin{align}
		Q^+_{ij} &= \hat{r}_i \hat{r}_j - \hat{\phi}_i \hat{\phi}_j \\
		Q^{\times}_{ij} &= \hat{r}_i \hat{\phi}_j + \hat{\phi}_i \hat{r}_j
	\end{align}
	The time-dependent parts of the moments are then expressed through the decomposition
	\begin{align}
		I_{ij} &= a_+ Q^+_{ij} + a_\times Q^{\times}_{ij} \\
		J_{ij} &= j_+ Q^+_{ij} + j_\times Q^{\times}_{ij}
	\end{align}
	
	The mass quadrupole amplitudes, to 1PN, are then
	\begin{equation}
		a_+ = M R_{\text{orbit}}^2(1+\varepsilon)\left[\chi + \left(\frac{10 + \beta^4\mu}{14D} + \eta s_T (a_e + a_L)\right)\frac{v^2}{c^2} + B\,\frac{GM}{R_{\text{orbit}}c^2}\right], \qquad a_\times = 0,
		\label{eq:aplus}
	\end{equation}
	with $\chi = 1 + \kappa_Q u^2/(1+\varepsilon)$, $s_T = \pm 1$ the sign of $T_{\text{tot}}$, assumed constant along the rod, and
	\begin{align}
		\mu &= \frac{m_{\text{rod}}}{M}, \qquad \beta = \frac{L}{R_{\text{orbit}}}, \qquad D = 6 + \beta^2 \mu, \qquad \varepsilon = \frac{\beta^2 \mu}{6}, \qquad \mathbb{L} = \ln\frac{1+\beta}{1-\beta}\\
		B &= \frac{\beta(4\mu - 5) - 6\mu \mathbb{L}}{2\beta D} + \eta s_T (b_e + b_L) - \frac{\beta\mu^2}{2D}\left[\frac{U_{\text{rod}}(L)}{G\lambda} - 1 + \eta s_T\left(\ln\frac{4L}{\Delta} - \frac{29}{12}\right)\right], \nonumber\\
		a_e &= \frac{\beta^3(10 + \beta\mu)}{5D}, \qquad b_e = -\frac{\beta(\beta^3 + \beta^4 - 12\mu - 12\beta\mu - 4\beta^2\mu) + 6(1+\beta)\mu \mathbb{L}}{2\beta(1+\beta)D}, \nonumber\\
		a_L &= \frac{2(1 - \beta^3)}{D}, \qquad b_L = -\frac{(1 + \beta + \beta^2)(1 - \beta^2 + 4\mu)}{2(1+\beta)D} .
	\end{align}
	with $u = S/(M R_{\text{orbit}} c)$ and, for a thin rod, $U_{\text{rod}}(L) = G\lambda\left[\ln\frac{4L}{\Delta} + \frac{1}{4}\right]$. At second order in the spin, each spinning sphere acquires oblateness about its spin axis, with the spin-induced quadrupole $Q^{ij}_A = - \kappa_Q \frac{S^2}{M c^2} \hat{\phi}^{\langle i} \hat{\phi}^{j \rangle}$, where $\kappa_Q$ is the dimensionless spin-induced quadrupole parameter~\cite{Yagi_2017}. It measures the rotational deformation of the body and is distinct from the tidal Love numbers, though related. For black holes, $\kappa_Q=1$, and for typical neutron stars, $\kappa_Q \sim 2-12$~\cite{LaarakkersPoisson1999}.
	
	The current quadrupole amplitudes need a bit more care, since the integral is formally over a non-compact term and hence diverges. The standard treatment is to take a carefully constructed finite part of the integral~\cite{Blanchet2014}. Carefully performing the integration results in the amplitudes
	\begin{align}
		j_+ &= 0\\
		j_\times &= \frac32 R_{\text{orbit}} S \left[ 1 - \frac{1}{21} \frac{v^2}{c^2}\right]
	\end{align}
	
	The mass octupole term vanishes at the Newtonian level, due to exchange symmetry. At 1PN, the spin terms contribute non-trivially, resulting in
	\begin{align}
		o_+ &= 0\\
		o_\times &= -  \frac{R_{\text{orbit}}^3 S \omega_{\text{orbit}}}{c^2}
	\end{align}
	
	The current octupole amplitudes enter already at 1PN order, so the Newtonian level suffices. They are straightforwardly computed to be
	\begin{align}
		k_+ &= \omega_{\text{orbit}} \left( \frac13 M R_{\text{orbit}}^4 + \frac{1}{15} \lambda L^5 \right)\\
		k_\times &= 0
	\end{align}
	
	\subsubsection{Fluxes}
	Finally, the momentum flux at 1PN order is~\cite{Racine_2009}
	\begin{align}
		\frac{dP^i}{dt} &= \frac{G}{c^7}\left[\frac{2}{63}I^{(4)}_{ijk}I^{(3)}_{jk} + \frac{16}{45}\epsilon_{ijk}I^{(3)}_{ja}J^{(3)}_{ka}\right] \nonumber\\
		&\quad + \frac{G}{c^9}\,\frac{4}{63}J^{(4)}_{ijk}J^{(3)}_{jk} .
		\label{eq:momflux}
	\end{align}
	The energy flux is likewise
	\begin{equation}
		P_E = \frac{G}{5c^5}I^{(3)}_{ij}I^{(3)}_{ij} + \frac{G}{c^7}\,\frac{16}{45}J^{(3)}_{ij}J^{(3)}_{ij},
		\label{eq:enflux}
	\end{equation}
	
	The fluxes can be easily re-expressed in terms of the amplitudes just derived by inserting their defining expansions $(a_+, j_+, o_+, k_+) Q^+_{ij} + (a_{\times},j_{\times}, o_{\times}, k_{\times}) Q^{\times}_{ij}$, where for the octupoles the expansion applies to the components with one index along $\hat{z}$, finding
	\begin{equation}
		\frac{dP^z}{dt} = \frac{G}{c^7}\left[\frac{2048}{45}\omega_{\text{orbit}}^6\left(a_+j_\times - a_\times j_+\right) + \frac{512}{63}\omega_{\text{orbit}}^7\left(o_+a_\times - o_\times a_+\right)\right] + \frac{G}{c^9}\,\frac{1024}{63}\omega_{\text{orbit}}^7\left(k_+j_\times - k_\times j_+\right),
		\label{eq:Fz}
	\end{equation}
	\begin{equation}
		P_E = \frac{128\,G}{5c^5}\omega_{\text{orbit}}^6\left(a_+^2 + a_\times^2\right) + \frac{2048\,G}{45c^7}\omega_{\text{orbit}}^6\left(j_+^2 + j_\times^2\right).
		\label{eq:P}
	\end{equation}
	where the in-plane components of the momentum flux vanish since every contraction in Eq.~\ref{eq:momflux} is directed along $\hat{z}$. Inserting the amplitudes into Eq.~\ref{eq:Fz}, we find the recoil force to 1PN order
	\begin{equation}
		F_z = -\frac{1024}{15}\,\frac{G M S R_{\text{orbit}}^3 \omega_{\text{orbit}}^6}{c^7}(1+\varepsilon)\left[\chi + \left(\frac{26 + \beta^2\mu + 2\beta^4\mu}{14D} + \eta s_T (a_e + a_L)\right)\frac{v^2}{c^2} + B\,\frac{GM}{R_{\text{orbit}}c^2}\right]
	\end{equation}
	For a light rod, $\mu \rightarrow 0$ and $\eta \rightarrow 1$, the bracket reduces to $1 + \kappa_Q u^2 + \left(\frac{13}{42} + \frac{s_T}{3}\right)\frac{v^2}{c^2} - \frac{5 + s_T}{12}\frac{GM}{R_{\text{orbit}}c^2}$.

    \subsection{Post-Newtonian Orbital Evolution} \label{sec:postnewtonorbit}
	
	To maintain a constant radius, the central rod connecting the two spheres must maintain a constant mechanical force to prevent inspiral and is presumed to be driven by an external drive. Moreover, the rod must apply a constant torque to keep the spin vectors of each mass tangent to the circular trajectory. To estimate these forces, we need to understand the evolution of the orbital parameters. To maintain consistent expressions, we work to the first post-Newtonian order in the energy, angular momentum, and Kepler relation of the free binary, which estimates the inspiral that the rod must prevent. 
	
	As in~\cite{maggioregw}, we define the frequency-related parameter
	\begin{equation}
		x = \left( \frac{2 G M \omega_{\text{orbit}}}{c^3} \right)^{2/3}
	\end{equation}
	Then the total energy of the binary system is
	\begin{equation}
		E_{T} = \frac{- M c^2 x(t)}{4} \left( 1 - \frac{37}{48}x(t) \right) + \frac{2}{5} M r_0^2 \omega_{\text{spin}}^2
	\end{equation}
	where we have used the classical formula for the energy due to the spinning masses.
	The total angular momentum is
	\begin{equation}
		J_{T} = \frac{G M^2}{c \sqrt{x(t)}} \left( 1 + \frac{37}{24} x(t) \right)
	\end{equation}
    where the spins do not contribute since their sum vanishes identically.
	Finally, the Kepler relation between the orbital frequency and radius is
	\begin{equation}
		R_{\text{orbit}} = \frac{G M}{x(t) c^2} \left( 1 - \frac{11}{12} x(t) \right)
	\end{equation}
	
	The radiation reaction would induce evolution of the orbital parameters, namely $R_{\text{orbit}}$ and $\omega_{\text{spin}}$, were it not counteracted by the rod and the drive. Solving the system $\dot{E}_{T} = - P_{E}$ and $\dot{J}_{T} = - P_{J_z}$, we find the following evolution
	\begin{align}
		\dot{R}_{\text{orbit}} &= \frac{96 G \omega_{\text{orbit}} P_{J_z}  }{c^4 x(t)^2 \left( -24 + 37 \cdot 2^{2/3} \left( \frac{G M \omega_{\text{orbit}}}{c^3}\right)^{2/3} \right)} \\
		\dot{\omega}_{\text{spin}} &= 0
	\end{align}
	The spin magnitude remains constant, since the radiated energy and angular momentum satisfy $P_E = \omega_{\text{orbit}} P_{J_z}$, and the torque of the rod is perpendicular to the spin, which preserves $S_{\mu}S^{\mu}$~\cite{Papapetrou1951}.

	We can now compute the relevant forces required to maintain the configuration. The radial inspiral must be counteracted by a tangential force, supplied by an external drive and summed over both spheres, whose magnitude is 
	\begin{equation}
		F_{\dot{R}_{\text{orbit}}} = \frac{P_E}{\omega_{\text{orbit}} R_{\text{orbit}}}
	\end{equation}
	Finally, there is a gyroscopic torque the rod must exert to maintain the spin vectors tangent to the circular trajectory, which is equal to 
	\begin{equation}
		\tau_{\text{gyro}} = \frac{2}{5} M r_0^2 \omega_{\text{orbit}} \omega_{\text{spin}}
	\end{equation}
    At 1PN order, this torque is slightly reduced. A spin carried along the fixed orbit would, if unrestrained, precess about $\hat{z}$ in the same sense as the orbit at the rate
    \begin{equation}
        \Omega = \omega_{\text{orbit}}\left[\frac{GM}{R_{\text{orbit}}c^2} - \frac{v^2}{2c^2}\right],
    \end{equation}
    which combines the geodetic and gravitomagnetic precessions with the Thomas precession due to the radial force of the rod~\cite{MTW}. On a Keplerian orbit it reduces to the familiar $\frac{7}{8}\frac{GM}{R_{\text{orbit}}c^2}\omega_{\text{orbit}}$~\cite{Kidder1995}. The torque the rod must supply in the rest frame of each sphere is therefore
    \begin{equation}
        \tau = \tau_{\text{gyro}}\left[1 - \frac{GM}{2R_{\text{orbit}}c^2} + \frac{v^2}{c^2}\right]
             = S\,\omega_{\text{orbit}}\left[1 + \frac{GM}{2R_{\text{orbit}}c^2} + \frac{v^2}{c^2}\right],
    \end{equation}
    where the second form uses the harmonic-coordinate spin $S$ of Sec.~\ref{sec:sourcemodel}. The correction to $\tau_{\text{gyro}}$ is $-4\times10^{-8}$ in Example 1 and $-3.4\times10^{-2}$ in Example 2 below. The orbital plane itself does not precess. The spin-orbit and spin-spin terms that would tilt it depend on the spins through $\vec{S}_1+\vec{S}_2$ and $\hat{L}_{\text{orbit}}\cdot\vec{S}_{1,2}$~\cite{Kidder1995}, which vanish for equal masses with equal and opposite in-plane spins, and the torques the rod applies to the two spins are equal and opposite.
	
	Moreover, whenever the operating frequency $\omega_{\text{orbit}}$ departs from the Keplerian frequency $\omega_K = \sqrt{g/R_{\text{orbit}}}$, with $g = \frac{GM}{4 R_{\text{orbit}}^2} + \frac{2 G \lambda L}{R^2_{\text{orbit}} - L^2}$, the rod must supply a radial force
	\begin{equation}
		F_{\text{radial}} = M \omega_{\text{orbit}}^2 R_{\text{orbit}} - \frac{GM^2}{4 R_{\text{orbit}}^2} - \frac{2 G M\lambda L}{R_{\text{orbit}}^2 - L^2}
	\end{equation}
	which is positive for tension.

    \subsubsection{Magnitude Analysis}

    Before studying specific numerical examples, we wish to understand the typical scales of the parameters in the recoil expression. For this, we drop the higher order corrections in the mass quadrupole amplitude and look at the recoil acceleration. Let $a$ be a desired acceleration, then we solve for the mass scale of the spheres that would produce it. We find
    \begin{equation}
        M = \frac{75 a c^7}{1024 G r_0^2 R_{\text{orbit}}^3 \omega_{\text{orbit}}^6 \omega_{\text{spin}}}
    \end{equation}
    This is the mass scale that will produce a recoil acceleration on the order of $a$. We notice immediately the entire scale is multiplied by the ratio 
    \begin{equation}
    \frac{c^7}{G} \sim 3.3 \times 10^{69} kg \frac{m^4}{s^5}
    \end{equation}
    This means that the ratio
    \begin{equation}
        \frac{a }{r_0^2 R_{\text{orbit}}^3 \omega_{\text{orbit}}^6 \omega_{\text{spin}}}
    \end{equation}
    must overcome an exceedingly large number to produce reasonable mass scales. This is not unique to this problem, but instead fundamental to general relativity. Material within spacetime affects the geometry only after a multiplication by $\frac{G}{c^4} \sim 8.3 \times 10^{-45} \frac{s^2}{kg m}$, hence why gravity is a weak force.

	\subsection{Numerical Examples}
	
	To develop intuition about the system, we perform some numerical computations. These numbers are representative order-of-magnitude estimates and should not be taken as precise values. Nonetheless, they provide insight into the typical scales required for generating a desired acceleration. To that end, the rod is assumed negligible relative to the dominant emissions from the revolving spheres.
	
	\subsubsection{Example 1}
	
	Consider the system where the radius of each mass is $30$ m, they both spin with frequency $\omega_{\text{spin}}/(2\pi) = \omega_{\text{orbit}}/(2\pi) = 200$ Hz, we take the optimal orientation of $\Theta=\Phi=0$, and the orbital radius = $49.3$ m. Finally, the density we take to be that of a neutron star of $10^{17} \frac{kg}{m^3}$. This results in a mass approximately $15\%$ of the lunar mass compressed into a region of approximately $1.1\times 10^5 m^3$. With these parameters, the total recoil force is $570{,}000$ newtons. The rod and the external drive must exert the following forces and torques
	\begin{align*}
		F_{\dot{R}_{\text{orbit}}} &= 3.4\times10^{13} N\\
		\tau_{\text{gyro}} &= 6.4\times10^{30} Nm\\
		F_{\text{radial}} &= 2.4\times10^{27} N
	\end{align*}
	The dominant load is obviously the gyroscopic torque that is required to maintain the spin orientations along the entire trajectory. For this configuration, the orbital frequency is chosen close to the Keplerian frequency of $199.7$ Hz, reducing the strain on the rod by matching to the gravitational pull already present from the circulating masses.

    \subsubsection{Example 2}

    We consider now an astrophysical-scale scenario of two gravitationally bound neutron stars parked at a fixed radius. Using results from~\cite{Steiner_2013}, we take two $1.4$ solar mass neutron stars with radius $11$ kilometers. We fix the orbital radius to $30$ kilometers and have them orbit at a sub-Keplerian frequency of $\omega_{\text{orbit}}/(2\pi) = 43.4$ Hz. We also fix $\omega_{\text{spin}}/(2\pi) = 100$ Hz and $\Theta = \Phi = 0$. With this configuration, the persistent recoil force is $F_z \simeq -5.5\times10^{31}$ newtons. Using the non-relativistic force equation with the total mass $2M$, neglecting the mass of the rod, we find the resulting recoil acceleration of the system to be $a_z \simeq 1$ g, roughly equal to the acceleration due to Earth's gravity (PN corrections modify this by a few percent).

    Naturally, the forces on the rod are also extreme. We find

    \begin{align*}
		F_{\dot{R}_{\text{orbit}}} &= 2.2\times10^{35} N\\
		\tau_{\text{gyro}} &= 2.3\times10^{43} Nm\\
		F_{\text{radial}} &= -1.4\times10^{41} N
	\end{align*}
    The dominant energy condition of Sec.~\ref{sec:sourcemodel}, $\lambda c^2 \geq |T_{\text{tot}}|$, requires this rod to have a mass of at least $2L\,|F_{\text{radial}}|/c^2 \approx 5.9\times10^{28}$ kg, about $2\%$ of one neutron star, and a rod saturating the bound has a sound speed equal to $c$. We propose no material for it. Identifying one is outside the scope of this paper.

    For the delta-V figure of merit in Sec.~\ref{sec:energybudget},  $\mathcal{M}_i = 2M$ and $\alpha c = 9.0 \times 10^{-3}$, so each $\mathrm{km\,s^{-1}}$
    requires $E_{\text{in}} \simeq 1.9\times10^{44}$~J $\simeq 3.7 \times 10^{-4}\, \mathcal{M}_i c^2$, which is gained in roughly $100$s.

    \subsection{Tidal Effects} \label{sec:tides}
    
    The point-particle treatment above neglects tides, which enter without any power of $1/c$. In the frame rotating with the orbit, the tidal field of the partner is constant with principal axis $\hat{r}$. Since each sphere spins about $\hat{\phi}$, perpendicular to $\hat{r}$, the tidal field rotates in the body frame at $\omega_{\text{spin}}$ and its quadrupolar part oscillates at $2\omega_{\text{spin}}$. No synchronous state exists for this engine unless $\omega_{\text{spin}}=0$.
    
    For $2\omega_{\text{spin}}$ well below the fundamental quadrupole mode frequency $\omega_f$, the tide is adiabatic. With the tidal Love number $k_2$ defined by the induced quadrupole $Q_{ij} = -\frac{2}{3}k_2 r_0^5\, \mathcal{E}_{ij}/G$~\cite{FlanaganHinderer2008, Hinderer2008}, the static bulge rescales the mass quadrupole amplitude, and hence the recoil force, by an overall factor
    \begin{equation}
        \frac{\delta a_+}{a_+} = \frac{k_2}{4}\left(\frac{r_0}{R_{\text{orbit}}}\right)^5 .
    \end{equation}
    In the constant-time-lag model of tidal friction~\cite{Hut1981}, with lag time $\Delta\tau$, each sphere is heated at the rate
    \begin{equation}
        \dot{E}_{\text{tide}} = 6\, k_2\, \Delta\tau\, \frac{G M^2 r_0^5}{(2R_{\text{orbit}})^6}\, \omega_{\text{spin}}^2
    \end{equation}
    and feels a braking torque $\dot{E}_{\text{tide}}/\omega_{\text{spin}}$ on its spin. A non-zero tidal torque means that $\dot{\omega}_{\text{spin}}=0$ requires a drive on the spins, and that $\alpha$ then measures thrust per unit radiated power rather than per unit input power.
    
    Taking $\omega_f^2 = \frac{4}{5}GM/r_0^3$ for a homogeneous sphere~\cite{Lamb1932}, Example 2 has $2\omega_{\text{spin}}/\omega_f = 0.12$. The static tide then changes the recoil by $1.7\times10^{-3}\,k_2$, with $k_2 \simeq 0.05$--$0.12$ for neutron-star models of this compactness~\cite{Hinderer2008}, and tidal heating remains below the radiated power if $k_2\,\Delta\tau < 4.3\times10^{-7}$ s. Viscous dissipation in neutron stars is known to be weak~\cite{BildstenCutler1992}. Example 1 has $2\omega_{\text{spin}}/\omega_f = 0.53$ and $r_0/R_{\text{orbit}} = 0.61$, so its tide is dynamical and lies outside both the adiabatic results above and the point-particle treatment of Sec.~\ref{sec:postnewton}. We leave its tidal response to future work.

	\subsection{Final Remarks on this Engine}
	
	This concept of a gravitational engine is interesting in that it takes inspiration from compact object dynamics, specifically the black hole superkick phenomenon and the BMS balance laws. It is a simple construction but requires tremendous and futuristic materials. This is due primarily to the vast torques the central rod must supply to keep the spin vectors in the correct orientation. A fascinating extension to this idea can do away with the internal angular momentum altogether, greatly simplifying the mechanical requirements of the engine.
    The torques on the rod are fairly complicated. We attempted here to model the dominant effects, though neglected the precise mechanism with how the rod attaches to the spheres, leading to the pure couple approximation. In reality, some sort of bearing or yoke would be the attachment mechanism with its own stresses.

	\section{Towards a Purely Directional Emission} \label{sec:endfireengine}
	Kinnersley's photon rocket~\cite{Kinnersley1969, Damour1995} is an exact solution of general relativity in which a point mass accelerates by anisotropically emitting null radiation. Since null radiation can in principle be arbitrarily collimated, a photon rocket can reach the maximum thrust-to-power ratio $\alpha=1/c$. It has been shown that the Kinnersley photon rocket itself emits no gravitational radiation~\cite{Damour1995}, while Bonnor and Piper~\cite{Bonnor_1997} demonstrated that rocket motion can be powered by gravitational waves alone through the interference of quadrupole and octupole terms. In Sec.~\ref{sec:engine}, we demonstrated a similar effect through mass- and current-quadrupole emissions. However, it remains unclear how close a gravitational wave source can come to purely one-directional emission. In this section, we derive the limits on the directivity of gravitational wave emitters and construct configurations that approach the photon-rocket limit, while greatly simplifying the configuration of the preceding section.
	
	\subsection{No exactly one-sided source} \label{sec:noonesidedsource}
	We first demonstrate that purely unidirectional emission of radiation is impossible. Consider a finite source of spatial extent $R_s$. Its far-zone radiation pattern has a multipole content that falls off rapidly beyond $l \sim kR_s$ for wavenumber $k$. This pattern is real-analytic on the sphere since the far-field amplitude is a Fourier transform of the source evaluated at wavevector $k \hat{n}$. A non-negative analytic function that vanishes on an open set, such as a hemisphere, must vanish identically by the identity theorem. Hence, no source of finite size can confine its gravitational radiation to a single hemisphere, and $\alpha c < 1$ strictly. The photon rocket evades this since null dust is the geometric-optics limit of radiation, which corresponds to the limit $kR_s \rightarrow \infty$.
	
	\subsection{Multipole Bounds}
	
	Motivated by the observation that Sec.~\ref{sec:engine} found $\alpha c \leq 2/3$ for a pure quadrupole and Sec.~\ref{sec:noonesidedsource} shows that $\alpha c=1$ is unattainable,  we derive the maximum theoretical efficiency as a function of the multipole content of the asymptotic radiation. The efficiency of the engine is the recoil force per unit radiated power, Eq.~\ref{eq:efficiency}. Define the complex strain as $h = h_+ - i h_\times$ and $\hat{n}$ the emission direction. The radiated power and linear momentum are then~\cite{Thorne1980,Ruiz2008}
	\begin{equation}
		P_E \propto \oint |\dot{h}|^2 d \Omega, \qquad \frac{d \vec{P}}{dt} \propto \oint \hat{n} |\dot{h}|^2 d \Omega
	\end{equation}
	The recoil force is defined as $\vec{F}_{\rm{recoil}} = - \frac{d \vec{P}}{dt}$. Hence, the instantaneous efficiency metric becomes
	\begin{equation} \label{eq:efficiencyexplicit}
		\alpha c = \frac{ \left| \oint \hat{n} |\dot{h}|^2 d\Omega \right| }{\oint |\dot{h}|^2 d\Omega} \leq 1
	\end{equation}
	where equality holds only if all the power leaves in a single direction.
	
	Now let $\hat{e}$ be the unit vector anti-parallel to $F_{\rm{recoil}}$. Then the numerator is $\oint (\hat{n}\cdot \hat{e})|\dot{h}|^2 d\Omega$. Rotate the axes such that $\hat{e} = \hat{z}$, then $\hat{n}\cdot \hat{e} = \cos(\theta)$. The strain has spin weight $-2$, so we can expand the asymptotic radiation field as
	\begin{equation}
		r \dot{h} = \sum_{l=2}^{\infty} \sum_{m=-l}^l N_{lm}(t) \ylm (\theta,\phi)
	\end{equation}
	We wish to understand the efficiency metric as a function of the multipolar content of the asymptotic gravity data. For that, we fix a maximum degree to $l \leq l_{\rm{max}}$ and assume there is no multipole content beyond $l_{\rm{max}}$. We write $\psi = r \dot{h}$ and $\langle \psi | A | \psi \rangle = \oint \psi^* A \psi d \Omega$. Then the efficiency metric becomes a normalized matrix element
	\begin{align}
		\alpha c &= \frac{ \langle \psi | \cos(\theta) | \psi \rangle}{\langle \psi | \psi \rangle}\\
		\psi &\in \rm{span}\{ \ylm ; 2 \leq l \leq l_{\rm{max}}\} \equiv V_{l_{\rm{max}}}
	\end{align}
	We recognize this matrix element as a standard Rayleigh quotient. Thus, its maximum value is determined by its maximum eigenvalue. In other words, $(\alpha c)_{\rm{max}}$ is the largest eigenvalue of $\cos(\theta)$ restricted to the subspace $V_{l_{\rm{max}}}$.
	
	The matrix elements of different orders vanish by orthogonality, as $\cos(\theta)$ does not depend on $\phi$. The matrix is therefore block diagonal, with one block for each order $m$, which acts on $l = l_0,\dots,l_{\rm{max}}$ with $l_0 = \max(|m|,2)$. Within each block, we have
	\begin{align}
		\cos(\theta) \ylm &= c_{l+1} \ylm[l+1,m] + d_l \ylm + c_l \ylm[l-1,m]\\
		d_l &= \frac{2m}{l(l+1)},\qquad c_l = \frac1l \sqrt{ \frac{(l^2-m^2)(l^2-4)}{(2l-1)(2l+1)}}
	\end{align}
	Notice that a single mode already carries momentum, for which $\alpha c = |d_l|$. For $l=m=2$, we recover $\alpha c = \frac23$ from Sec.~\ref{sec:engine}.
	
	These blocks can be diagonalized in closed form. With $x = \cos(\theta)$, the spin-weighted spherical harmonics are Jacobi polynomials times a fixed prefactor,
	\begin{equation}
		\ylm \propto e^{i m \phi} (1-x)^{a/2} (1+x)^{b/2} P_{l-l_0}^{(a,b)}(x), \qquad a = |m-2|, b = |m+2|
	\end{equation}
	A general element of the block with azimuthal number $m$ is thus
	\begin{equation}
		\psi = e^{im \phi} \sqrt{w(x)} q(x), \qquad w(x) = (1-x)^a (1+x)^b
	\end{equation}
	where $q(x)$ is an arbitrary polynomial of degree at most $n-1$, with $n = l_{\rm{max}}-l_0+1$ the size of the block, which are linear combinations of the Jacobi polynomials. The Rayleigh quotient becomes
	\begin{equation}
		\alpha c = \frac{ \int_{-1}^1 x |q(x)|^2 w(x) dx}{\int_{-1}^1 |q(x)|^2 w(x)dx}
	\end{equation}
	Now let $x_1<\dots<x_n$ be the zeros of $P_n^{(a,b)}$ and $w_k>0$ the weights of the $n$-point Gauss-Jacobi quadrature, which is exact for polynomials of degree at most $2n-1$. Since both $x|q|^2$ and $|q|^2$ are of degree at most $2n-1$, then 
	\begin{equation}
		\int_{-1}^1 x|q|^2 w dx \leq x_n \int_{-1}^1 |q|^2 w dx
	\end{equation}
	with equality if and only if $q(x)$ vanishes at $x_1,\dots,x_{n-1}$, i.e. $q(x) \propto P_n^{(a,b)}(x)/(x-x_n)$. Hence, the largest eigenvalue of the block is the largest zero of $P_n^{(a,b)}$. 
	
	Now, it still remains to choose the azimuthal number $m$. The pattern must be concentrated towards $\theta=0$, i.e. $x=1$. The prefactor $(1-x)^{a/2}$ vanishes there unless $a=0$, which therefore requires $m=2$ (verified numerically to high $l$). Thus, we arrive at the maximum possible efficiency for any gravitational rocket emitting multipolar content up to a maximum $l_{\rm{max}}$,
	\begin{equation}
		(\alpha c)_{\rm{max}} (l_{\rm{max}}) = \text{Largest Zero of }P_{l_{\rm{max}}-1}^{(0,4)}(x)
	\end{equation}
	
	The largest zero of $P_n^{(a,b)}$ lies at $x_n = \cos(\theta_1)$ with $\theta_1 \sim j_{a,1} / (n + \frac{a+b+1}{2})$ for large $n$, where $j_{a,1}$ is the first positive zero of the Bessel function $J_a$~\cite{Szego1975}. With $m=2$, we find
	\begin{equation} \label{eq:asymptotic}
		(\alpha c)_{\rm{max}}(l_{\rm{max}}) \sim 1 - \frac{j_{0,1}^2}{2(l_{\rm{max}}+\frac32)^2}, \qquad j_{0,1} \sim 2.4048
	\end{equation}
	The deficit there falls off as $1-(\alpha c)_{\rm{max}} \sim \frac{2.89}{l_{\rm{max}}^2}$, which corresponds to the diffraction limit. Multipoles up to $l_{\rm{max}}$ resolve angles down to $\theta \sim \frac{1}{l_{\rm{max}}}$, and a beam of that width has $1 - \langle \cos(\theta)\rangle \sim \frac{1}{l_{\rm{max}}^2}$.
	
	\begin{table}[h]
		\centering
		\begin{tabular}{lcccccccc}
			\toprule
			$l_{\rm{max}}$ & 2 & 3 & 4 & 6 & 10 & 20 & 50 & 100 \\
			\midrule
			$(\alpha c)_{\rm{max}}$ & 0.6667 & 0.8273 & 0.8920 & 0.9452 & 0.9776 & 0.99370 & 0.998908 & 0.999719 \\
			Eq.~\eqref{eq:asymptotic} & 0.7640 & 0.8572 & 0.9044 & 0.9486 & 0.9781 & 0.99374 & 0.998910 & 0.999719 \\
			\bottomrule
		\end{tabular}
		\caption{The bound as a function of the highest multipole $l_{\rm{max}}$, and its large-$l_{\rm{max}}$ approximation.}
		\label{tab:bound}
	\end{table}
	
	As seen in Table~\ref{tab:bound}, the bound approaches unity rapidly, but at a steep price. In a compact slow-motion source, the amplitude of the $l$-th multipole is suppressed by $(v/c)^{l-2}$, and the current quadrupole by $v/c$. Collimation therefore requires multipoles of comparable strength up to high $l$, which within a single body would necessitate relativistic internal motion.
	
	\subsection{End-Fire Arrays} \label{sec:endfiresubsec}
	
	With these fundamental bounds on the efficiency of gravitational rocketry, we introduce a slight modification to the previously described engine. Rather than relying on internal motion, the higher multipoles can instead be supplied by different configurations of the emitters. Taking inspiration from end-fire electromagnetic antennas, consider $N$ identical engines placed along the $z$ axis with rigidly fixed spacing $d$, phase-locked so that the gravitational wave phase of engine $n$ lags by $n\delta$ and devoid of internal angular momentum, such that the spheres in each emitter are non-spinning. The rigid spacing is presumed to be fixed by a vertical rod along the net angular momentum vector. While each engine remains a slow-motion source, the array spans a fraction of a wavelength or more. We work purely in the leading order linearized gravity description to elucidate the concept. At this level, the coherent emission leads to a net momentum flux at future null infinity, which requires then an equal and opposite force on the source. We ignore additional complications like tidal effects and radiation tails.
	
	With the $N$ emitters, the far-zone pattern is the single-engine pattern multiplied by an array factor
	\begin{equation}
		A_N(\theta) = \left| \sum_{n=0}^{N-1} e^{i n (k d \cos(\theta) - \delta)} \right|^2, \qquad k = \frac{2 \omega_{\text{orbit}}}{c}
	\end{equation}
	exactly as for end-fire antenna arrays~\cite{Hansen1938}, with gravitational wavelength $\lambda_{\rm{gw}} = 2\pi/k$. Remarkably, even elements with no internal spin, whose individual patterns are symmetric $(u=0)$, produce a large forward thrust when arranged in this way. The full linear momentum flux derivation is relegated to App.~\ref{app:endfireapp}. Optimizing $d$ and $\delta$ for each $N$, the efficiencies and relative total emitted power are displayed in Table~\ref{tab:endfirearrays}.
	
\begin{table}[htbp]
	\centering
	\begin{tabular}{lcccc}
		\hline
		$N$ & $\alpha c$ & $d/\lambda_{\rm{gw}}$ & $\delta$ (rad) & $P/(N P_1)$ \\
		\hline
		2 & 0.678 & 0.250 & 2.03 & 0.81 \\
		4 & 0.776 & 0.248 & 1.89 & 0.93 \\
		8 & 0.867 & 0.322 & 2.08 & 1.29 \\
		16 & 0.923 & 0.351 & 2.21 & 1.51 \\
		32 & 0.957 & 0.364 & 2.28 & 1.70 \\
		\hline
	\end{tabular}
	\caption{Efficiencies in converting radiated power into usable thrust. Total emitted power relative to $N$ single emitters is also compared, showing how the emitted waveforms of each individual emitter can constructively or destructively interfere.}
	\label{tab:endfirearrays}
\end{table}
	
	\begin{figure}[h!]
	\centering
	\includegraphics[width=0.85\textwidth]{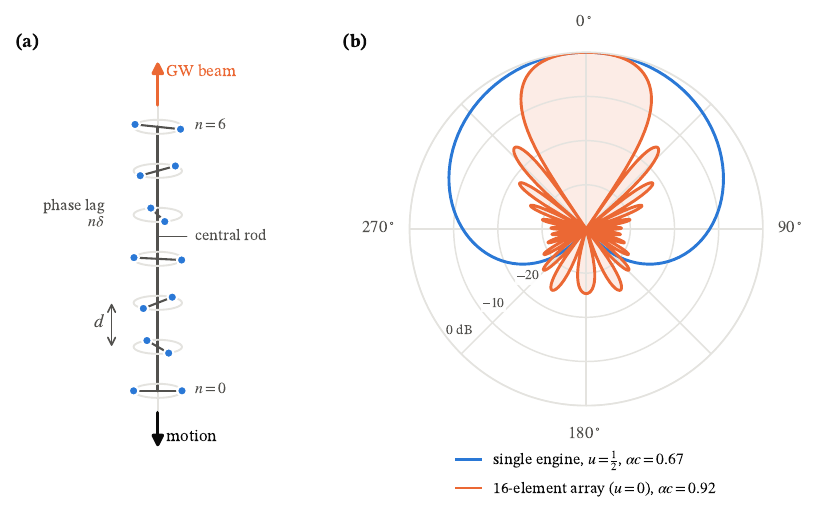}
	\caption{End-fire array of phase-locked engines. (a) Engines along the thrust axis, spaced by $d$, with the gravitational wave phase of engine $n$ lagging by $n\delta$. The array emits its radiation along $+z$ and is pushed toward $-z$, like a rocket. (b) Emitted power per solid angle relative to its peak, on a decibel scale running from $0$ dB at the outer ring to $-40$ dB at the center, with $\theta$ measured from the $+z$ axis. The lower hemisphere, toward the direction of motion, still receives a small fraction of the power, which manifests as an inefficiency. The single engine of Sec.~\ref{sec:engine} at its optimal spin $u=\frac{1}{2}$ radiates the pattern $(1+\cos\theta)^4$ with $\alpha c = 2/3$, the quadrupole bound, and is displayed in blue for reference. The optimized 16-element array, displayed in orange, reaches $\alpha c = 0.92$ even with non-spinning elements ($u=0$).}
	\label{fig:endfire}
	\end{figure}
	
	For $N=2$, the unconstrained optimum lies at $d\rightarrow 0$, with $\alpha c \rightarrow 0.72$ and a vanishing radiated power, so for that row we fix $d=\lambda_{\rm{gw}}/4$ and optimize only $\delta$. Here $P/(N P_1)$ is the total radiated power of the array relative to $N$ isolated elements. This generically differs from unity because each element also does work against the fields of the others. These interference terms can contribute positively or negatively. This effect arises not from post-Newtonian corrections but purely from the classical interference of the emitted radiation.
	
	For elements like those of Example~2 (setting the internal spin to zero), the gravitational wavelength is around $3450$ km, placing the elements $860$--$1260$ km apart. A 16-element array then produces a thrust of $1.4\times10^{35}$~N from $4.4\times10^{43}$~W. This is more than three orders of magnitude above the single spinning element of Example~2, and within $8\%$ of the photon-rocket limit. Fig.~\ref{fig:endfire} showcases an example of such an array, where $N=7$ is chosen for illustration. The corresponding velocity gain follows from Sec.~\ref{sec:energybudget}. With $\mathcal{M}_i = 32M = 8.9\times10^{31}$~kg and $\alpha c = 0.923$, each $\mathrm{km\,s^{-1}}$ requires $E_{\text{in}} \simeq 2.9\times10^{43}$~J $\simeq 3.6\times10^{-6}\,\mathcal{M}_i c^2$, about a hundred times less per unit mass than the single spinning element, and the array gains it in $0.66$~s at an acceleration of $1.5\times10^{3}\,\mathrm{m\,s^{-2}}$.

	\subsection{Final Remarks on this Engine}
	
	This engine is a simple modification from Sec.~\ref{sec:engine} but introduces vastly more favorable attributes. For one, the internal angular momentum of each sphere can be set to zero, which vastly reduces the total stress on the supporting rod. Additionally, we've shown that the efficiency of the engine can approach unity by stacking a small number of individual emitters in an optimal configuration. This optimal stacking remarkably highly collimates the emitted radiation and contributes strong higher-order multipoles without requiring strongly relativistic internal motion. This favors laboratory experiments due to its simple construction, for much smaller choices of parameters.

    The physics for this construction is particularly interesting. Each individual emitter is mass-symmetric and, on its own, radiates no net linear momentum. The recoil force in this engine comes from each individual emitter interacting with the retarded linearized gravitational field of the other emitters. In the harmonic gauge, this field has three pieces:
    \begin{itemize}
        \item $h_{00}$, which acts on the receiving emitter's mass distribution
        \item $h_{0i}$, the gravitomagnetic part, which acts on the mass current of the receiving emitter
        \item $h_{ij}$, the spatial part, which acts on the emitters stresses
    \end{itemize}
	If the interaction were instantaneous, the forces between any two emitters would be equal and opposite and there would be no thrust. Because the field is retarded and the emitters are phase-lagged, the mutual forces no longer cancel. All three parts contribute at the same order when the spacing is comparable to the wavelength. In linearized theory, the time-averaged total force on the array is equal and opposite to the linear momentum flux radiated to future null infinity. 

    This array has a net angular momentum, so spinning up the engine and maintaining its output requires a corresponding input of angular momentum. The influence on the ship is then to spin it in the opposite direction. Potential ways of mitigating this are to split the array into two equal oppositely-rotating partitions of emitters, where the orbital phase lag in one partition becomes an orbital phase advance in the other. This slightly reduces the overall efficiency but at the added benefit of radiating no angular momentum. Another mechanism could be to maintain slow, high-inertia flywheels paired with each emitter. This would maintain the full efficiency at the added cost of the flywheels continuously absorbing angular momentum that is lost through emission.

	\section{Conclusion} \label{sec:conclusion}
	
	We have shown, by way of explicit models, that a steady thrust can be generated by gravitational radiation alone, without the complicated geometries or matter couplings considered previously, and we have determined how efficiently this can be done. The first concept utilizes two identical compact spheres held on a fixed circular orbit by a rod, with equal and opposite spins kept tangent to the orbit, radiating through the interference of their mass and spin-induced current quadrupoles. Emission is preferentially directed along the orbital axis, and the resulting recoil force is constant in time, given at leading order by
    \begin{equation}
            F_z = -\frac{1024}{15}\,\frac{G M S R_{\text{orbit}}^3\,\omega_{\text{orbit}}^6}{c^7}\cos\Theta ,
    \end{equation}
    where $S$ is the spin of each sphere and $\Theta$ is the angle between the spins and the orbital tangent. The dependence on the spin orientation mirrors the superkick configurations of binary black holes. We computed the first post-Newtonian correction to this recoil, including the mass, stresses, internal energy, and self-gravity of the rod. For two $1.4\,M_\odot$ neutron stars of radius $11$~km held at an orbital radius of $30$~km, with orbital and spin frequencies of $43.4$~Hz and $100$~Hz, the recoil is of order $10^{31}$~N and the resulting acceleration is close to that of the Earth's gravity.

    The efficiency of any such engine is limited. No source of finite extent can confine its radiation to a single hemisphere, and for radiation containing multipoles up to $l = l_{\rm{max}}$, the thrust-to-power ratio is bounded by
    \begin{equation}
            \alpha c \leq x_{\rm{max}}, \qquad x_{\rm{max}} = \text{largest zero of } P^{(0,4)}_{l_{\rm{max}}-1} ,
    \end{equation}
    giving $\alpha c \leq 2/3$ for the pure quadrupole, with the bound approaching unity as $1 - 2.89/l_{\rm{max}}^2$ for large $l_{\rm{max}}$. The single engine reaches the quadrupole bound only at spins for which the surfaces of the spheres would move faster than light. At attainable spins its efficiency is
    \begin{equation}
            \alpha c \simeq \frac{16}{15}\,\frac{r_0^2\,\omega_{\text{spin}}}{c\,R_{\text{orbit}}} ,
    \end{equation}
    which is below $10^{-2}$ for the neutron-star example.

    We have also proposed a second engine concept that can supply high multipole amplitudes through spatial extent, without tremendous internal motion. Taking inspiration from end-fire antennas, $N$ non-spinning, phase-locked emitters are stacked along their common orbital angular momentum axis. Each emitter radiates symmetrically in isolation, so the thrust arises entirely from the interference between them, and in linearized theory the retarded mutual forces on the emitters balance exactly the radiated momentum flux. With the spacing and phase optimized, the efficiency reaches $\alpha c = 0.78$ for $N=4$, $0.92$ for $N=16$, and $0.96$ for $N=32$, and in the limit $N \rightarrow \infty$ the array realizes the gravitational analogue of a collimated photon rocket. As an illustration, sixteen pairs of non-spinning $30$~m spheres at neutron-star density ($10^{17}\,\mathrm{kg\,m^{-3}}$), each orbiting at a radius of $49.3$~m and $200$~Hz and spaced by roughly $260$~km, produce a thrust of $1.6\times10^{11}$~N from $5.1\times10^{19}$~W, within $8\%$ of the photon-rocket limit.

    Several idealizations underlie these results. The thrust of the first engine is constant only while the rod holds the spins tangent to the orbit and an external drive replaces the radiated energy and angular momentum, with tidal braking requiring a further drive on the spins. The rod is treated as inextensible and attached to the spheres as a pure couple. In the neutron-star example it must sustain a gyroscopic torque of $2.3\times10^{43}$~N\,m, and no material is proposed for it. Tidal deformation and dissipation in the spinning spheres are estimated only in the adiabatic regime, which covers the neutron-star example but not the $30$~m spheres. The array is treated at leading order in linearized gravity, neglecting tides and radiation tails, and since the thrust acts on the emitters themselves through their mutual radiation fields, the array is the engine and any payload must be mechanically attached to it.

    Since $\alpha c < 1$ for any finite source, a gravitational wave engine can at best approach a photon rocket of the same power. Its distinguishing feature is the exhaust itself. Gravitational radiation interacts negligibly with intervening matter, which opens the door to propulsion concepts whose exhaust can be neither shielded nor absorbed, and which is correspondingly difficult to detect, though not out of reach of current and future gravitational wave observatories. If such gravitational engines existed in the universe, their sustained gravitational-wave emission could be sought with LIGO/Virgo and future detectors such as LISA and (B-)DECIGO, where sensitivity permits. Unlike chirping binary inspirals, engines operating at fixed frequencies would emit approximately monochromatically. Observed signal amplitudes and motion-induced Doppler shifts could help constrain the engines’ masses and velocities, characterize their signatures, and potentially enable precise tracking. The source-strain expressions in Sec.~\ref{sec:eng1basictheory} and the phased-array model in Sec.~\ref{sec:endfiresubsec} and App.~\ref{app:fullexp} could be extended to develop waveform templates incorporating detector response and source motion. These templates could support future searches using machine learning and matched filtering of open gravitational-wave data to identify candidate technosignatures. These signals would need to be distinguished from rotating Neutron stars, r-mode oscillations, Boson clouds, light compact binaries far from merger, among other near-monochromatic signals.
    
    The engines described here are far beyond foreseeable technology, but none of their idealizations affects the bounds on $\alpha c$, which are properties of the radiation field itself and hold however the source is built. Gravitational wave propulsion therefore becomes a quantitative design problem, with a well-defined figure of merit, a sharp upper bound for each multipole order, and, as far as we can tell, the first precisely defined sources whose performance can be computed and compared against these bounds. Natural next steps include a post-Newtonian treatment of the array's mutual dynamics, the stability of the driven orbit, and the search for compact sources that close the gap between attainable efficiencies and the efficiency bounds. Gravitational waves have so far been studied almost exclusively as signals to be detected. We hope this work marks the beginning of their study as something that can be engineered.

	\appendix

    \section{Full Flux Expressions} \label{app:fullexp}
	The full energy flux per solid angle, averaged over a complete cycle, is

    \begin{align}
    \frac{d P_E}{d \Omega} =& \frac{G\,\omega_{\text{orbit}}^6}{4\pi c^7}\Bigl\{2c^2A_q^2\left(1+6\cos^2\theta+\cos^4\theta\right) + 32\,c\,A_cA_q\cos\Theta\cos\theta\left(1+\cos^2\theta\right) \notag\\
    &\quad + \frac{A_c^2}{2}\left[16\left(1+6\cos^2\theta+\cos^4\theta\right) - \sin^2\Theta\sin^2\Phi\left(15+96\cos^2\theta+17\cos^4\theta\right)\right]\Bigr\}
    \end{align}
    
    The angular momentum flux per solid angle is
    
    \begin{align}
    \frac{dP_{J,x}}{d\Omega} &= \frac{G\,\omega_{\text{orbit}}^5}{16\pi c^7}\Bigl\{8c^2A_q^2\cos\theta\left(\cos^2\theta+3\right) + 32\,c\,A_cA_q\cos\Theta\left(3\cos^2\theta+1\right) \notag\\
    &\quad + 2A_c^2\cos\theta\left[16\cos^2\theta+48 - \sin^2\Theta\sin^2\Phi\left(17\cos^2\theta+45\right)\right]\Bigr\}\sin\theta\cos\phi \\[8pt]
    \frac{dP_{J,y}}{d\Omega} &= \frac{G\,\omega_{\text{orbit}}^5}{16\pi c^7}\Bigl\{8c^2A_q^2\cos\theta\left(\cos^2\theta+3\right) + 32\,c\,A_cA_q\cos\Theta\left(3\cos^2\theta+1\right) \notag\\
    &\quad + 2A_c^2\cos\theta\left[16\cos^2\theta+48 - \sin^2\Theta\sin^2\Phi\left(17\cos^2\theta+45\right)\right]\Bigr\}\sin\theta\sin\phi \\[8pt]
    \frac{dP_{J,z}}{d\Omega} &= \frac{1}{\omega_{\text{orbit}}}\frac{dP_E}{d\Omega}
    \end{align}

    \section{End-fire Array Derivation} \label{app:endfireapp}
	
	Here we derive the linear momentum flux of the end-fire array of Sec.~\ref{sec:endfireengine} from the array factor. Let $x = \cos(\theta)$ and
	\begin{equation}
		K \equiv \frac{G M^2 R_{\text{orbit}}^4\, \omega_{\text{orbit}}^6}{c^5} .
	\end{equation}
	
	\subsection{Pattern of the array}
	
	For a single element without spin, $A_c = 0$, the energy flux of App.~\ref{app:fullexp} with $A_q = 2 M R_{\text{orbit}}^2$ reduces to
	\begin{equation} \label{eq:elementpattern}
		\frac{dP_1}{d\Omega} = \frac{2K}{\pi}\, E(x), \qquad E(x) = 1 + 6x^2 + x^4 ,
	\end{equation}
	whose integral over the sphere is the quadrupole power $P_1 = \frac{128}{5} K$. This pattern is even in $x$, so a single element radiates no net linear momentum.
	
	Element $n$ of the array sits at $z_n = n d$ and its gravitational wave phase lags by $n\delta$. In the far zone, the distance from element $n$ to the observer is $r - n d \cos(\theta)$, so its strain differs from that of element $0$ only by the phase factor $e^{\,i n (k d \cos(\theta) - \delta)}$ with $k = 2\omega_{\text{orbit}}/c$. Since all elements share the same orientation, their polarization patterns are identical and the strains add coherently,
	\begin{equation}
		\frac{dP}{d\Omega} = \frac{dP_1}{d\Omega}\, A_N(\theta), \qquad
		A_N(\theta) = \left| \sum_{n=0}^{N-1} e^{\,i n (k d x - \delta)} \right|^2 .
	\end{equation}
	Writing the squared modulus as a double sum and collecting terms with equal separation $s = |n - m|$, of which there are $N - s$ pairs, the array factor becomes
	\begin{equation} \label{eq:arrayfactorexpanded}
		A_N(\theta) = N + 2 \sum_{s=1}^{N-1} (N - s) \cos\!\big[s\,(k d\, x - \delta)\big] .
	\end{equation}
	
	\subsection{Momentum flux}
	
	The radiation pattern is axisymmetric after averaging over an orbit, so only the $z$ component survives
	\begin{equation}
		\frac{dP^z}{dt} = \frac{1}{c} \oint \frac{dP}{d\Omega}\, \cos(\theta)\, d\Omega
		= \frac{4K}{c} \int_{-1}^{1} x\, E(x)\, A_N(x)\, dx .
	\end{equation}
	After inserting Eq.~\ref{eq:arrayfactorexpanded} and expanding, the constant term and the terms in $\cos(s k d\, x)$ multiply the odd function $x E(x)$ and integrate to zero. Only the terms in $\sin(s k d\, x)$ remain
	\begin{equation} \label{eq:fluxintermediate}
		\frac{dP^z}{dt} = \frac{8K}{c} \sum_{s=1}^{N-1} (N - s) \sin(s\delta) \int_{-1}^{1} x\, E(x)\, \sin(s k d\, x)\, dx .
	\end{equation}
	The remaining integral is evaluated by expanding in Legendre polynomials,
	\begin{equation}
		x\, E(x) = x + 6x^3 + x^5 = \tfrac{176}{35} P_1(x) + \tfrac{128}{45} P_3(x) + \tfrac{8}{63} P_5(x) ,
	\end{equation}
	and using $\int_{-1}^{1} P_\ell(x)\, e^{i a x}\, dx = 2\, i^\ell j_\ell(a)$, with $j_\ell$ the spherical Bessel functions. For odd $\ell$ this gives $\int_{-1}^{1} P_\ell(x) \sin(a x)\, dx = 2\,(-1)^{(\ell-1)/2} j_\ell(a)$, so that
	\begin{equation}
		\int_{-1}^{1} x\, E(x)\, \sin(a x)\, dx = 2\, \mathcal{S}(a), \qquad
		\mathcal{S}(a) = \tfrac{176}{35}\, j_1(a) - \tfrac{128}{45}\, j_3(a) + \tfrac{8}{63}\, j_5(a) .
	\end{equation}
	Inserting this into Eq.~\ref{eq:fluxintermediate}, the linear momentum flux of the array is finally
	\begin{equation} \label{eq:arrayflux}
		\frac{dP^z}{dt} = \frac{16\, G M^2 R_{\text{orbit}}^4\, \omega_{\text{orbit}}^6}{c^6} \sum_{s=1}^{N-1} (N - s)\, \sin(s\delta)\; \mathcal{S}(s\, k d) ,
	\end{equation}
	and the recoil force on the array is $\vec{F}_{\text{recoil}} = -\frac{dP^z}{dt}\, \hat{z}$.
	
	\subsection{Radiated power and efficiency}
	
	The total power follows similarly. Starting from
	\begin{equation}
		E(x) = \tfrac{16}{5} P_0(x) + \tfrac{32}{7} P_2(x) + \tfrac{8}{35} P_4(x) ,
	\end{equation}
	and using the relation between the integrated Legendre polynomials and Bessel functions, we find the total radiated power to be
	\begin{equation} \label{eq:arraypower}
		P = K \left[ \frac{128}{5} N + 16 \sum_{s=1}^{N-1} (N - s)\, \cos(s\delta)\; \mathcal{C}(s\, k d) \right], \qquad
		\mathcal{C}(a) = \tfrac{16}{5}\, j_0(a) - \tfrac{32}{7}\, j_2(a) + \tfrac{8}{35}\, j_4(a) .
	\end{equation}
	The first term is $N P_1$, and the sum is the interference between elements, which is why $P/(N P_1)$ in Table~\ref{tab:endfirearrays} differs from unity. The efficiency of the array is the ratio
	\begin{equation}
		\alpha c = \frac{c}{P}\, \frac{dP^z}{dt}
		= \frac{16 \sum_{s=1}^{N-1} (N - s)\, \sin(s\delta)\, \mathcal{S}(s\, k d)}{\frac{128}{5} N + 16 \sum_{s=1}^{N-1} (N - s)\, \cos(s\delta)\, \mathcal{C}(s\, k d)} ,
	\end{equation}
	which depends only on $N$, $kd$ and $\delta$. Maximizing it over $kd$ and $\delta$ gives those relevant columns in Table~\ref{tab:endfirearrays}.
	
	Several features are apparent from Eq.~\ref{eq:arrayflux}. The flux contains no single-element term, since every contribution comes from a pair of elements. It vanishes when $\delta$ is an integer multiple of $\pi$, when the elements are in phase or in antiphase, and for vanishing spacing, where $\mathcal{S}(s\,kd) \simeq \frac{176}{105}\, s\, k d$. A net momentum flux therefore requires both a spatial offset and a phase offset between the elements.
	
	    \subsection{Forces on the emitters}
	
	The momentum carried away by the radiation must be balanced by a force on the array. Here we show this directly, by computing the force that each element feels in the gravitational field of the others.
	
	Consider two elements on the $z$ axis a distance $D$ apart, with the gravitational wave phase of the upper one lagging by $\Delta$. The mass quadrupole of an element is $I_{ij}(t) = 2 M R_{\text{orbit}}^2\, \hat{n}_i \hat{n}_j$ with $\hat{n} = \langle \cos(\omega_{\text{orbit}} t - \varphi), \sin(\omega_{\text{orbit}} t - \varphi), 0 \rangle$, where $\varphi = 0$ for the lower element and $\varphi = \Delta/2$ for the upper one. In linearized gravity and in the harmonic gauge, the retarded field of a source of quadrupole moment $I_{ij}$, at a distance $r$ large compared with its spatial scale, is~\cite{Thorne1980}
	\begin{equation} \label{eq:quadfield}
		\bar{h}^{00} = \frac{2G}{c^2}\, \partial_i \partial_j \left[ \frac{I_{ij}(u)}{r} \right], \qquad
		\bar{h}^{0i} = -\frac{2G}{c^3}\, \partial_j \left[ \frac{\dot{I}_{ij}(u)}{r} \right], \qquad
		\bar{h}^{ij} = \frac{2G}{c^4}\, \frac{\ddot{I}_{ij}(u)}{r},
	\end{equation}
	with $u = t - r/c$ and $h_{\mu\nu} = \bar{h}_{\mu\nu} - \frac{1}{2}\eta_{\mu\nu}\bar{h}$. These expressions hold both in the near zone and in the wave zone.
	
	The conservation law $\nabla_\mu T^{\mu\nu} = 0$ can be simply written as~\cite{LandauLifshitz1975}
    \begin{equation}
        \partial_\mu \left( \sqrt{-g}\, T^{\mu}{}_{\nu} \right) = \frac{1}{2} \sqrt{-g}\, T^{\alpha\beta} \partial_\nu g_{\alpha\beta}
    \end{equation}
    For a body in the gravitational field $h_{\mu\nu}$ of another, the time-averaged force is therefore
	\begin{equation}
		\langle F_i \rangle = \left\langle \frac{1}{2} \int d^3x\, T^{\alpha\beta}\, \partial_i h_{\alpha\beta} \right\rangle .
	\end{equation}
	Expanding $h_{\alpha\beta}$ about the center of the receiving element, and using the definition of the multipole moments, gives
	\begin{equation} \label{eq:forceexpansion}
		\langle F_i \rangle = \frac{1}{2} \left\langle \frac{c^2}{2}\, I_{jk}\, \partial_i \partial_j \partial_k h_{00} + c\, \dot{I}_{jk}\, \partial_i \partial_k h_{0j} + \frac{1}{2}\, \ddot{I}_{jk}\, \partial_i h_{jk} \right\rangle ,
	\end{equation}
	up to corrections of relative order $(R_{\text{orbit}}/D)^2$ and $v^2/c^2$. The three terms are the couplings of the mass distribution, the mass currents and the stresses of the receiving element due to the field of the emitting one.
	
	Inserting the field of Eq.~\ref{eq:quadfield} into Eq.~\ref{eq:forceexpansion} and averaging over an orbit, the forces along the axis are
	\begin{align}
		F_{\text{upper}}(D, \Delta) &= \frac{G M^2 R_{\text{orbit}}^4}{D^6} \Big[ -30 - 3\, p(q) \cos(\Delta - 2q) + 2q\, s(q) \sin(\Delta - 2q) \Big], \label{eq:fupper} \\
		F_{\text{lower}}(D, \Delta) &= \frac{G M^2 R_{\text{orbit}}^4}{D^6} \Big[ +30 + 3\, p(q) \cos(\Delta + 2q) + 2q\, s(q) \sin(\Delta + 2q) \Big], \label{eq:flower}
	\end{align}
	where
	\begin{equation}
		q = \frac{\omega_{\text{orbit}} D}{c} = \frac{kD}{2}, \qquad p(q) = 5 - 16q^2 + 16q^4, \qquad s(q) = 15 - 28q^2 + 16q^4 .
	\end{equation}
	For $q \rightarrow 0$ the interaction is instantaneous, and the two forces reduce to $\mp G M^2 R_{\text{orbit}}^4 (30 + 15\cos\Delta)/D^6$, the Newtonian attraction between two rotating quadrupoles. They are then equal and opposite, in accordance with standard Newtonian physics. For finite $q$, each element sees the field of the other with a phase equal to the lag minus or plus the propagation delay $2q = kD$, and the forces no longer cancel. Their sum is
	\begin{equation} \label{eq:pairsum}
		F_{\text{upper}} + F_{\text{lower}} = \frac{2\, G M^2 R_{\text{orbit}}^4}{D^6}\, \sin\Delta\, \Big[ 2q\, s(q) \cos(2q) - 3\, p(q) \sin(2q) \Big] .
	\end{equation}
	To compare with the radiated momentum, we note that the spherical Bessel functions in $\mathcal{S}$ combine into the elementary form
	\begin{equation}
		\mathcal{S}(a) = \frac{8}{a^6} \Big[ 3 \left( 5 - 4a^2 + a^4 \right) \sin a - a \left( 15 - 7a^2 + a^4 \right) \cos a \Big] ,
	\end{equation}
	which at $a = 2q = kD$ is $\mathcal{S}(kD) = \left[ 3\, p(q) \sin(2q) - 2q\, s(q) \cos(2q) \right] / (8 q^6)$. Equation~\ref{eq:pairsum} is therefore
	\begin{equation} \label{eq:pairidentity}
		F_{\text{upper}} + F_{\text{lower}} = -\frac{16\, G M^2 R_{\text{orbit}}^4\, \omega_{\text{orbit}}^6}{c^6}\, \sin\Delta\; \mathcal{S}(kD) .
	\end{equation}
	
	In the array, element $n$ feels the force
	\begin{equation}
		F_n = \sum_{m < n} F_{\text{upper}}\big( (n-m) d,\, (n-m) \delta \big) + \sum_{m > n} F_{\text{lower}}\big( (m-n) d,\, (m-n) \delta \big) .
	\end{equation}
	Summing over all elements and collecting the $N - s$ pairs with separation $s d$ and phase difference $s\delta$, Eq.~\ref{eq:pairidentity} gives
	\begin{equation}
		\sum_{n=0}^{N-1} F_n = -\frac{16\, G M^2 R_{\text{orbit}}^4\, \omega_{\text{orbit}}^6}{c^6} \sum_{s=1}^{N-1} (N - s)\, \sin(s\delta)\; \mathcal{S}(s\, k d) = -\frac{dP^z}{dt} ,
	\end{equation}
	which is exactly minus the momentum flux of Eq.~\ref{eq:arrayflux}. The total force on the emitters equals the linear momentum radiated to infinity.
	
	The same calculation with spatial derivatives replaced by temporal derivatives gives the rate at which each element exchanges energy with the field of the others. The total energy lost in this way by a pair is $16 K \cos\Delta\, \mathcal{C}(kD)$, which is precisely the interference term of the radiated power in Eq.~\ref{eq:arraypower}.
	
	For the optimized 16-element array of Sec.~\ref{sec:endfireengine}, every element is pushed toward $-z$, with $F_n$ ranging from $-2.3\times10^{9}$ N on the leading element to $-1.2\times10^{10}$ N further along the array, and $\sum_n F_n = -1.6\times10^{11}$ N. At large separation, $F_{\text{upper}} \simeq 32\, G M^2 R_{\text{orbit}}^4\, \omega_{\text{orbit}}^5 \sin(\Delta - kD)/(c^5 D)$, which falls off only as $1/D$, as expected of a force exerted by radiation. This completes the analysis of the end-fire array configuration of Sec.~\ref{sec:endfiresubsec}.

    \section*{Declaration of AI use}
    The author used Claude Fable 5.2 (Anthropic) and GPT Astra 5.2 (OpenAI) to assist with symbolic verifications of the calculations, literature searches, proofreading of the manuscript, editorial recommendations, and assistance in figure generation. All results were derived by hand, reviewed and verified by the author, who takes full responsibility for the content of this work.
    
	\ack{This work was carried out within the Advanced Propulsion Laboratory at Applied Physics, and I am deeply grateful to the laboratory for providing an environment where ambitious ideas in gravitational physics are pursued with both rigor and imagination. I owe particular thanks to Gianni Martire and Alexey Bobrick, whose enthusiasm for the project, insightful discussions, and careful comments on the manuscript sharpened this work considerably. I also greatly appreciate David Maibach for the fruitful discussions on the BMS balance laws and black hole kicks during the earliest phases of this project, which helped set its direction.}

    \bibliographystyle{iopart-num}
    \bibliography{references}
	
\end{document}